\documentclass[prb,twocolumn,aps,longbibliography,floatfix]{revtex4-2}
\usepackage{graphicx,amsmath,xcolor}
\usepackage[percent]{overpic}
\definecolor{targetbox}{RGB}{255,241,199}
\usepackage{hyperref}
\usepackage{subcaption}
\usepackage{float}
\usepackage{svg}
\usepackage{enumerate}
\usepackage{subfiles}

\usepackage{silence}
\usepackage{placeins}

\usepackage{hyperref}
\usepackage{mathtools}
\usepackage[T1]{fontenc}

\DeclarePairedDelimiterX\innerp[2]{\langle}{\rangle}{#1\delimsize\vert\mathopen{}#2}
\DeclarePairedDelimiterX\braket[2]{\langle}{\rangle}{#1\delimsize\vert\mathopen{}#2}
\DeclarePairedDelimiterX\braketOP[3]{\langle}{\rangle}{#1\,\delimsize\vert\,\mathopen{}#2\,\delimsize\vert\,\mathopen{}#3}
\DeclarePairedDelimiterX\ketbra[2]{\lvert}{\rvert}{#1\delimsize\rangle\!\delimsize\langle#2}
\DeclarePairedDelimiterX\outerp[2]{\lvert}{\rvert}{#1\delimsize\rangle\!\delimsize\langle#2}
\DeclarePairedDelimiterX\projector[1]{\lvert}{\rvert}{#1\delimsize\rangle\!\delimsize\langle#1}
\definecolor{sdsrev}{RGB}{200,0,0}

\newcommand{\subsecref}[1]{S-\Roman{section}.\arabic{subsection}}

\begin{document}
    \title{Machine-learning-based characterization and tuning of quantum dot arrays from simulated charge-sensor data}
    \author{Jacob R. Taylor}
    \author{Katharina Laubscher}
    \author{Sankar Das Sarma}
    \affiliation{Condensed Matter Theory Center and Joint Quantum Institute, Department of Physics, University of Maryland, College Park, Maryland 20742-4111 USA}
\begin{abstract}
We develop a machine-learning framework for the automated characterization and tuning of quantum dot arrays from realistically simulated charge-sensor data generated with the electrostatic modeling package QDFlow. First, a sensor-to-occupation network reconstructs absolute charge occupations from the noisy sensor signals, achieving a classification accuracy of $\approx98\%$ on the test set. The network can identify charge sectors even when no recognizable zero-occupation reference is present and retains reconstruction fidelities above $95\%$ on local four-dot windows in arrays containing up to 20 dots. Second, using the reconstructed occupations as inputs to separate networks, we infer effective onsite energies and charging interactions with only a modest reduction in accuracy compared with exact occupation inputs. Finally, a target-conditioned tuning network predicts plunger-voltage adjustments that bring the normalized onsite energies toward specified targets. Using reconstructed occupations, iterative tuning reduces the RMSE of the normalized onsite energies from $2.221$ initially to $0.283$ after one plunger-voltage update and $0.280$ after three updates. Together, these results provide a proof-of-principle demonstration of a machine-learning pipeline for quantum-dot array characterization and tuning based on simulated charge-sensor measurements.
\end{abstract}
\maketitle
\section{Introduction}
Semiconductor quantum-dot arrays are a promising platform for spin-based quantum information processing \cite{burkard2023semiconductor}. However, reliable operation requires careful characterization and tuning of individual devices. Disorder and fabrication imperfections lead to device-to-device variations in electrostatic properties, while capacitive cross-coupling complicates the relation between applied gate voltages and effective device parameters. In addition, drift can require repeated tuning of the same device. Charge stability diagrams (CSDs) provide valuable information about the charge configurations of quantum-dot arrays, but interpreting these measurements and identifying suitable gate voltages become increasingly challenging as the number of dots and control parameters grows.

These challenges have motivated considerable interest in automated quantum-dot characterization and tuning \cite{zwolak2023colloquium,zwolak2026perspective}. Machine-learning approaches have been developed to identify charge configurations and operating regimes and to automate gate-voltage tuning in single- and double-dot devices \cite{kalantre2019machine,durrer2020automated,zwolak2020autotuning}. Experimental demonstrations include automated searches for double-dot transport regimes in multidimensional gate-voltage spaces \cite{moon2020machine} and, more recently, fully autonomous tuning of an individual spin qubit~\cite{schuff2024fully} and a pair of spin qubits in a modular device~\cite{carlsson2026fullyautonomoustuningmodular}. Other studies have developed methods for reconstructing charge-state boundaries from sparse measurements \cite{krause2022coulomb,chatterjee2022autonomous}, identifying charge transitions and their connectivity using transformer-based networks \cite{hader2025automated,marchand2025end}, and automating charge-state annotation and virtual-gate calibration \cite{weber2026gannet,rao2025modular}.

Beyond identifying charge configurations and operating regimes, CSDs can also provide quantitative information about the effective parameters describing quantum-dot devices. For example, fitting Hubbard models to experimental CSDs allows charging energies and tunnel couplings to be extracted~\cite{wang2024efficient}, while automated analysis of charge transitions can provide estimates of relative lever arms and capacitive couplings~\cite{losert2026automated}. In our earlier work, we demonstrated that neural networks trained on simulated occupation CSDs can predict the full set of parameters of a disordered extended Hubbard model, including onsite energies, charging interactions, and tunnel couplings~\cite{taylor2025neural}. We subsequently extended this approach to spin-orbit coupling parameters and explored local-window parameter inference in larger arrays~\cite{taylor2026predicting,taylor2026large}.

Our previous studies, however, relied on clean occupation CSDs generated by directly varying the chemical potentials of the effective model. In experiments, charge occupations must instead be inferred from sensor signals measured as functions of gate voltages. These signals can contain contributions from several dots and are affected by noise, making the determination of absolute occupations particularly difficult when no recognizable zero-occupation reference is available. Moreover, the relation between plunger voltages and effective onsite energies is generally cross-coupled and can vary with the operating point. Related recent work has explored the inference of charging energies, lever arms, and tunnel couplings directly from simulated sensor CSDs using machine learning~\cite{kreft2026learningquantumdotarrays}. At the same time, even an accurate estimate of effective model parameters does not by itself determine the voltage adjustments required to reach a desired configuration.

In this work, we develop a machine-learning framework for the characterization and tuning of quantum-dot arrays using simulated charge-sensor data generated with the QDFlow package~\cite{buterakos2026qdflow}. QDFlow combines a self-consistent semiclassical Thomas--Fermi calculation of the electron density within the array with an electrostatic charging description of the resulting charge islands, neglecting coherent interdot tunneling. We consider disordered linear quantum-dot arrays with overlapping sensor responses and simulated measurement noise.
First, we train a vision-transformer-based network to reconstruct absolute charge occupations from noisy sensor CSDs of four-dot devices, achieving a classification accuracy of $97.56\%$ on the test set. The network identifies charge sectors even without a recognizable zero-occupation reference and maintains reconstruction fidelities above $95\%$ on local four-dot windows in arrays containing up to 20 dots after fine-tuning.

We then use the reconstructed occupations as inputs to separate networks for predicting effective onsite energies and charging interactions. We find that these parameters can be inferred with only a modest reduction in accuracy compared with predictions based on exact occupations. Finally, we develop a target-conditioned tuning network that predicts plunger-voltage adjustments to bring the normalized onsite energies toward specified targets while keeping the barrier voltages fixed. Using reconstructed occupations, iterative tuning reduces the root-mean-square error (RMSE) of the normalized onsite energies from $2.221$ initially to $0.283$ after one update and $0.280$ after three updates. Together, these results demonstrate that reconstructed charge occupations can provide a basis for both effective-model characterization and voltage tuning in simulated quantum-dot arrays.

The remainder of this paper is organized as follows. In Sec.~\ref{sec:model}, we introduce the physical model and describe the QDFlow simulations. In Sec.~\ref{sec:training_data}, we discuss the generation of the training data, while Section~\ref{sec:networks} presents the neural-network architectures and training procedures. In Sec.~\ref{sec:results}, we present our results on occupation reconstruction, effective charging-parameter prediction, and voltage tuning. Finally, we summarize our findings and discuss possible extensions of the framework in Sec.~\ref{sec:conclusion}.

\section{Physical Model and QDFlow Simulation}
\label{sec:model}

\begin{figure}[!tbp]
\centering
\includegraphics[width=\linewidth]{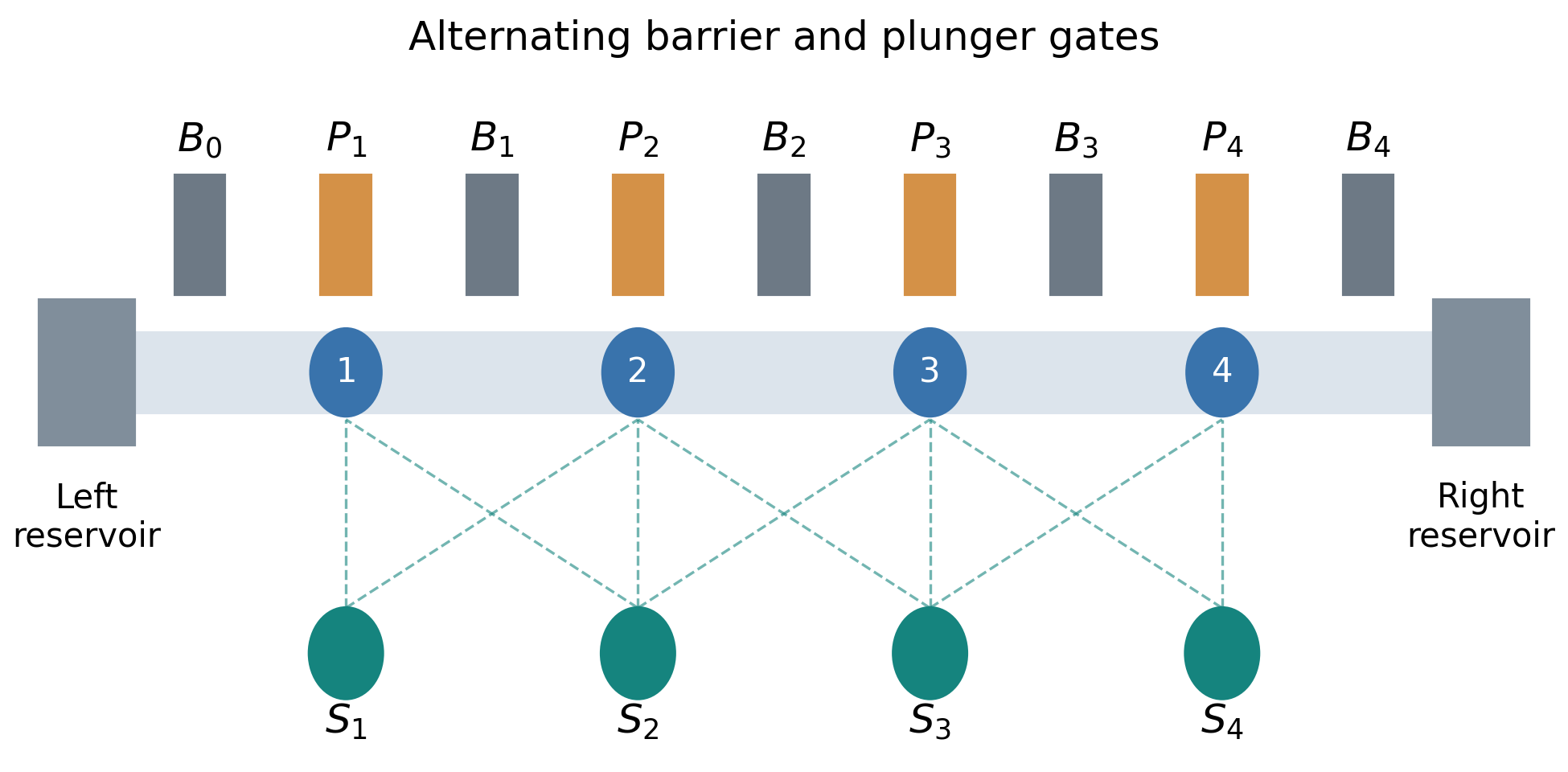}
\caption{Schematic of the four-dot device, not to scale. Alternating plunger gates $P_1$--$P_4$ and barrier gates $B_0$--$B_4$ define four quantum dots along a nanowire connected to reservoirs at both ends. Four laterally displaced charge sensors $S_1$--$S_4$ respond to the charge distribution along the wire. Each sensor responds to all four dots, with the dashed lines indicating the dominant sensor–dot couplings.}
\label{fig:device-schematic}
\end{figure}

We consider a linear array of four gate-defined quantum dots along a nanowire connected to electron reservoirs at both ends, as illustrated in Fig.~\ref{fig:device-schematic}. Alternating plunger and barrier gates shape the confinement potential, with the plunger gates primarily controlling the dot occupations and the barrier gates controlling the potential barriers between neighboring dots. Four nearby charge sensors detect changes in the electrostatic potential caused by the electrons confined in the array. Generally, each sensor responds to charge on several dots, such that its signal contains overlapping contributions from their occupations rather than providing a direct readout of any individual dot.

To generate simulated sensor data together with the corresponding charge occupations, we use the QDFlow package~\cite{buterakos2026qdflow}. QDFlow takes a set of absolute plunger settings $\widetilde V_{p_i}$ and barrier settings $V_{b_j}$ as input, which we collectively denote by a gate vector $\boldsymbol{V}_g$. Here, the gate lever arms are already absorbed into the input voltages: each gate setting is the potential, in mV, that the gate alone would produce at the nanowire directly beneath it. All plunger and barrier ``voltages'' quoted in this paper are gate settings in this sense. In addition to the gate voltages, the QDFlow simulations depend on parameters describing the electrostatics, geometry, and sensor configuration of the device, which are discussed in more detail in Sec.~\ref{sec:training_data}. From these inputs, QDFlow self-consistently determines an electron density profile within a semiclassical Thomas–Fermi approximation. Unlike fixed-capacitance models, this approach allows the charge islands and their charging energies to evolve with the applied voltages, including situations where islands disappear or neighboring dots merge. From the computed charge density, QDFlow identifies a set of charge islands and determines their continuous induced charges, collected in a vector $\boldsymbol Z$, as well as a density-dependent charging-energy matrix $\mathbf E$. The stable integer charge occupations $\boldsymbol Q$ are then obtained by minimizing
\begin{equation}
 E_{\rm ch}(\boldsymbol{Q})=(\boldsymbol{Q}-\boldsymbol{Z})^T
 \mathbf{E}(\boldsymbol{Q}-\boldsymbol{Z}).
 \label{eq:main-capacitance}
\end{equation}
Mapping these occupations onto the nominal dot channels provides the clean labels used to train our networks.

Beyond determining the charge occupations, QDFlow also calculates the Coulomb potential generated by the charge islands at each sensor location. QDFlow then produces a dimensionless sensor response $S$ by normalizing this potential by the screened Coulomb potential of a single electron located at the closest point on the nanowire~\cite{buterakos2026qdflow}. Starting from this clean sensor response, we further use QDFlow's noise-augmentation capabilities to introduce latching, unintended-dot transitions, transition broadening, and white, pink, and random-telegraph noise. The resulting noisy sensor signals are denoted by $\widetilde S=\mathcal A_{\boldsymbol\xi}[S]$, where $\boldsymbol\xi$ contains the sampled augmentation parameters. The resulting noisy sensor data serve as inputs to the charge-occupation reconstruction network described below.
Additional details of the electrostatic, sensor, and noise models are provided in Appendix~\ref{app:physical-model}.

\subsection{Effective charging parameters}

The charging-energy matrix $\mathbf E$ and induced charges $\boldsymbol Z$ obtained from QDFlow determine the electrostatic energy of each charge configuration. For characterizing and tuning the quantum-dot array, it is useful to express this energy in terms of effective onsite energies and charging interactions. To this end, we map Eq.~\eqref{eq:main-capacitance} onto the charging sector of an extended Hubbard model,
\begin{equation}
H_{\rm ch}=\sum_i\epsilon_i Q_i
+\sum_i\frac{U_i}{2}Q_i(Q_i-1)
+\sum_{i<j}V_{ij}Q_iQ_j.
\label{eq:charging-hamiltonian}
\end{equation}
Here $\epsilon_i$ is the effective onsite energy of island $i$, $U_i$ its onsite charging interaction, and $V_{ij}$ the interaction between islands $i$ and $j$. Each site $i$ corresponds to a resolved charge island, with $Q_i$ denoting its total electron occupation. Consequently, nominal dots that merge into a single island share one occupation number. Unlike a full quantum Hubbard model, this description includes only electrostatic charging energies, without explicitly resolving spin or orbital states or accounting for coherent hopping between islands.

Expanding Eq.~\eqref{eq:main-capacitance} at fixed gate voltages $\boldsymbol V_g$ and matching the coefficients of the occupation numbers gives
\begin{align}
U_i &= 2E_{ii},\nonumber\\ V_{ij}&=2E_{ij}\quad (i\ne j),\nonumber\\
\epsilon_i &= E_{ii}-2\sum_j E_{ij}Z_j.
\label{eq:charging-parameter-map}
\end{align}
This mapping reproduces the original capacitance energy up to the configuration-independent offset $\boldsymbol Z^T\mathbf E\boldsymbol Z$. Since $\mathbf E$ and $\boldsymbol Z$ depend on the applied gate voltages through the self-consistent charge density, the effective onsite energies and interactions are gate-dependent as well. We express these energies in units of the mean onsite charging interaction $\langle U\rangle$ averaged over the resolved charge islands at the gate setting where the parameters are evaluated.

\section{Training Data}
\label{sec:training_data}

The model described in Sec.~\ref{sec:model} allows us to calculate the charge occupations, effective charging parameters, and sensor responses for a given device and set of gate voltages. To generate training data for our neural networks, we now consider an ensemble of simulated devices with varying electrostatic and geometric properties. For each device, we generate two complementary datasets: paired sensor and occupation charge stability diagrams (CSDs) obtained from two-dimensional plunger-voltage sweeps, and a set of individual voltage configurations with their corresponding effective charging parameters. The paired sensor and occupation CSDs provide training data for the occupation-reconstruction network. The occupation CSDs, together with the corresponding effective charging parameters, also provide training data for the parameter-prediction networks. For voltage tuning, the occupation CSDs serve as inputs, while the voltage cloud supplies the target configurations and voltage–parameter information needed for training. The construction of these datasets is described in Secs.~\ref{subsec:csds} and \ref{subsec:voltage_cloud}, respectively.

To construct an ensemble of devices, we independently sample the additional QDFlow parameters for each realization. Specifically, we vary the Coulomb strength $K_0$ and short-distance regularization $\sigma$, the density-of-states coefficient $g_0$, inverse temperature $\beta$, the kinetic coefficient $c_k$, the gate-screening length, a common gate radius and height (with additional gate-to-gate height variations), the reservoir potentials, and the charge-sensor positions according to the distributions listed in Table~\ref{tab:qdflow-defaults}. These parameters are held fixed for all gate-voltage configurations associated with a given device. The default QDFlow sampling ranges are intended to capture device-to-device variations in electrostatic and geometric properties. For applications to experimental devices, these ranges could be calibrated to the relevant device family.

For each realization, we also introduce a fixed plunger-voltage reference vector $\boldsymbol V_{\rm ref}$, sampled independently from $\mathcal U(2,12)$~mV, with additional edge configurations included in the occupation-network training data (see Table~\ref{tab:qdflow-defaults}). We express the plunger voltages used for the CSD scans and subsequent tuning operations relative to this reference, denoting them by $\boldsymbol V_p$. The corresponding absolute voltages supplied to QDFlow are therefore $\widetilde{\boldsymbol V}_p=\boldsymbol V_{\rm ref}+\boldsymbol V_p$. The reference vector is treated as fixed but unknown during inference, introducing device-dependent offsets between the voltage coordinates used by the networks and the absolute gate settings. The barrier voltages are sampled once per device, with the internal barriers drawn from $\mathcal{U}(-9.5,-6.5)$~mV and the two reservoir barriers from $\mathcal{U}(-8.5,-5.5)$~mV. These settings are likewise held fixed and treated as unknown during inference.

\subsection{Charge Stability Diagrams}
\label{subsec:csds}

For each simulated device, we construct charge stability diagrams (CSDs) by scanning the plunger voltages while holding the barrier vector $\boldsymbol V_b$ fixed. We consider a separate two-dimensional scan for each pair of neighboring dots. The first scan coordinate, $V_0$, corresponds to a common-mode shift of all plunger voltages, while the second, $\delta v$, introduces a differential detuning by changing the voltages on the selected pair in opposite directions. For a pair indexed by $k\in\{1,\ldots,N-1\}$, where $N=4$ is the number of nominal sites, the reference-relative plunger voltages are given by
\begin{equation}
 \left[\boldsymbol V_p^{(k)}(V_0,\delta v)\right]_j=
 \begin{cases}
  V_0+\delta v, & j=k,\\
  V_0-\delta v, & j=k+1,\\
  V_0, & \text{otherwise}.
 \end{cases}
 \label{eq:csd-scan-vector}
\end{equation}
The corresponding absolute plunger voltages supplied to QDFlow are $\widetilde{\boldsymbol V}_p^{(k)}(V_0,\delta v)=\boldsymbol V_{\rm ref}+\boldsymbol V_p^{(k)}(V_0, \delta v)$. Both $V_0$ and $\delta v$ are evaluated at 30 points spanning $[-3,3]$~mV. This construction follows the neighboring-pair CSD representation used in our previous Hubbard-parameter prediction studies~\cite{taylor2025neural,taylor2026large,taylor2026predicting}, but uses experimentally controlled plunger voltages as scan coordinates rather than the dot chemical potentials.

At each point of these scans, QDFlow determines the charge occupations $\boldsymbol Q$ and clean sensor responses $S$. For each neighboring-pair scan, we retain the occupations and sensor responses of all four dots and sensors, rather than only those associated with the selected pair. Stacking the resulting maps for all three scans gives occupation and sensor tensors with axes $(c,k,V_0,\delta v)$, where $c$ indexes the nominal dot sites and their associated charge sensors. For the four-dot devices considered here, these tensors have shape $(4,3,30,30)$. This representation captures the response of the entire array to the applied voltage scans, including cross-coupling between different dots and sensors.

The clean occupation and sensor tensors, $Q$ and $S$, are generated once per device. From the latter, we obtain multiple noisy sensor realizations $\widetilde S=\mathcal A_{\boldsymbol\xi}[S]$ by independently sampling the augmentation parameters. We use three noise realizations per training device and one per test device. While the clean sensor signal in QDFlow vanishes when the array is empty, experimental sensor measurements may have unknown gains and offsets. To reduce sensitivity to these variations, we normalize each $30\times30$ sensor map by subtracting its mean and dividing by its standard deviation. The resulting noisy sensor tensors serve as inputs to the occupation-reconstruction network, with the corresponding clean occupation tensors providing the training labels.

The dataset for the occupation network contains 34,528 distinct device realizations for training and validation. By hashing the device seeds, we assign 31,025 devices to training and 3,503 to validation. The tuning and charging-parameter networks are fine-tuned on a subset of 14,886 devices, with 13,392 used for training and 1,494 for validation. Here, hashing at the device level ensures that all CSDs and noise realizations associated with a given device remain in the same split. An additional 1,000 devices form a separate test set.

\subsection{Voltage Cloud}
\label{subsec:voltage_cloud}

For voltage tuning, our goal is to find plunger-voltage adjustments that bring a device to a desired set of normalized effective onsite energies. Specifically, we define the normalized onsite energies at a given voltage setting $\boldsymbol V_p$ as $\boldsymbol y(\boldsymbol V_p)=\boldsymbol\epsilon(\boldsymbol V_p)/\langle U(\boldsymbol V_p)\rangle$ and denote the target vector by $\boldsymbol y^*$. Starting from a device that is initially at $\boldsymbol V_p^{(t=0)}=\boldsymbol 0$, the tuning network predicts successive voltage changes $\Delta\boldsymbol V_p^{(t)}=\boldsymbol V_p^{(t+1)}-\boldsymbol V_p^{(t)}$ that bring the device closer to the target. Since the initial voltage $\boldsymbol V_p^{(t=0)}$ is defined relative to the device-specific reference $\boldsymbol V_{\rm ref}$, its absolute value is unknown to the network.

To provide training data for the tuning network, we generate a ``voltage cloud'' for each device, consisting of up to 5000 plunger-voltage configurations $\boldsymbol V_{p,m}$ together with the corresponding effective onsite energies $\boldsymbol\epsilon_m$ and mean charging interaction $\langle U_m\rangle$ calculated via QDFlow. These sampled configurations serve two purposes: they provide device-specific tuning targets $\boldsymbol y^*=\boldsymbol y_m$ and allow us to interpolate the dependence $\boldsymbol y(\boldsymbol V_p)$ on the plunger voltages. We do not generate new CSDs at the individual voltage-cloud points, but use the same occupation CSD tensors described in Sec.~\ref{subsec:csds}.

Within the cloud, each component of the absolute voltage $\boldsymbol V_{p,m}+\boldsymbol V_{\rm ref}$ lies in the physically relevant interval $[2,12]$~mV, while coordinates are stored as relative voltages $\boldsymbol V_{p,m}$. About $50\%$ of points are sampled uniformly from this range. To handle cases where the device is already close to its target, the remaining $50\%$ are placed near $\boldsymbol V_{p,m}=\boldsymbol 0$ (or $\boldsymbol V_{\rm ref}$ in absolute terms). This helps prevent overshooting near the solution. When QDFlow does not resolve four separate islands, for example when dots merge, we construct a four-site charging description using nearby configurations with four resolved islands, extrapolating the onsite energies as described in Appendix~\ref{app:physical-model}.

\section{Neural networks}
\label{sec:networks}

The sensor-to-occupation network reconstructs the charge occupations from the noisy sensor CSDs, mapping the input tensor $\widetilde S$ to a predicted occupation tensor $\widehat Q$. To process these data with a two-dimensional image-based network, we combine the three adjacent-pair scans into a single image. Specifically, we first add an empty fourth scan plane, giving a tensor of shape $(4,4,30,30)$. The four scan planes are then concatenated along one image dimension to form a four-channel $120\times30$ image, which is subsequently zero-padded to $128\times32$.

\begin{figure}[tb]
\centering
\includegraphics[width=\linewidth]{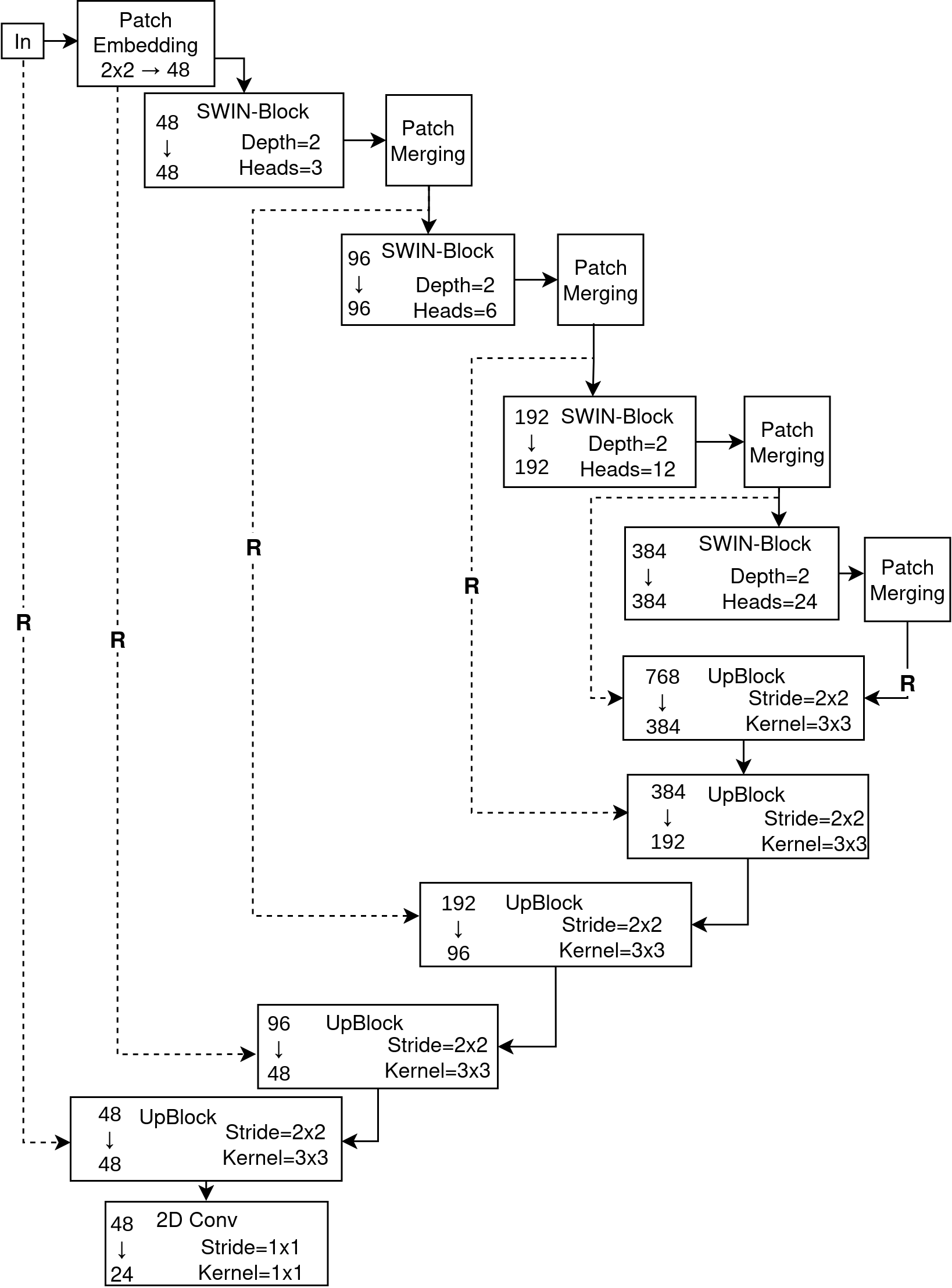}
\caption{Sensor-to-occupation network. Four noisy charge sensor maps form a multichannel image, which is divided into $2\times2$ patches. The encoder consists of four depth-two Swin-transformer stages with feature widths $(48,96,192,384)$ and $(3,6,12,24)$ attention heads, respectively. The decoder progressively upsamples the encoded features and combines them with features from the corresponding encoder stages through the dashed skip connections labeled $R$. A final $1\times1$ convolution maps 48 feature channels to 24 output logits, six per dot. These correspond to the occupation classes $0$, $1$, $2$, $3$, and $4+$, and a sixth output to mark merged charge islands in the merged-class model (see Sec.~\ref{subsec:results_occupation}).}
\label{fig:sensor-occupation-NN}
\end{figure}

We process this image using a two-dimensional Swin-UNETR with an encoder--decoder architecture (see Fig.~\ref{fig:sensor-occupation-NN}). The encoder uses hierarchical shifted-window transformer blocks to extract features at successively coarser scales, while the decoder employs residual convolutional upsampling blocks, joined to the corresponding encoder levels by skip connections, to recover the occupation maps. For each of the four dot sites, the network predicts an occupation class $0$, $1$, $2$, $3$, and $4+$ at each voltage point; the merged-class variant of Sec.~\ref{subsec:results_occupation} has a sixth class marking merged islands. The network is trained as a pixelwise classification problem using cross-entropy loss.

\begin{figure*}[tb]
\centering
\begin{overpic}[width=\textwidth]{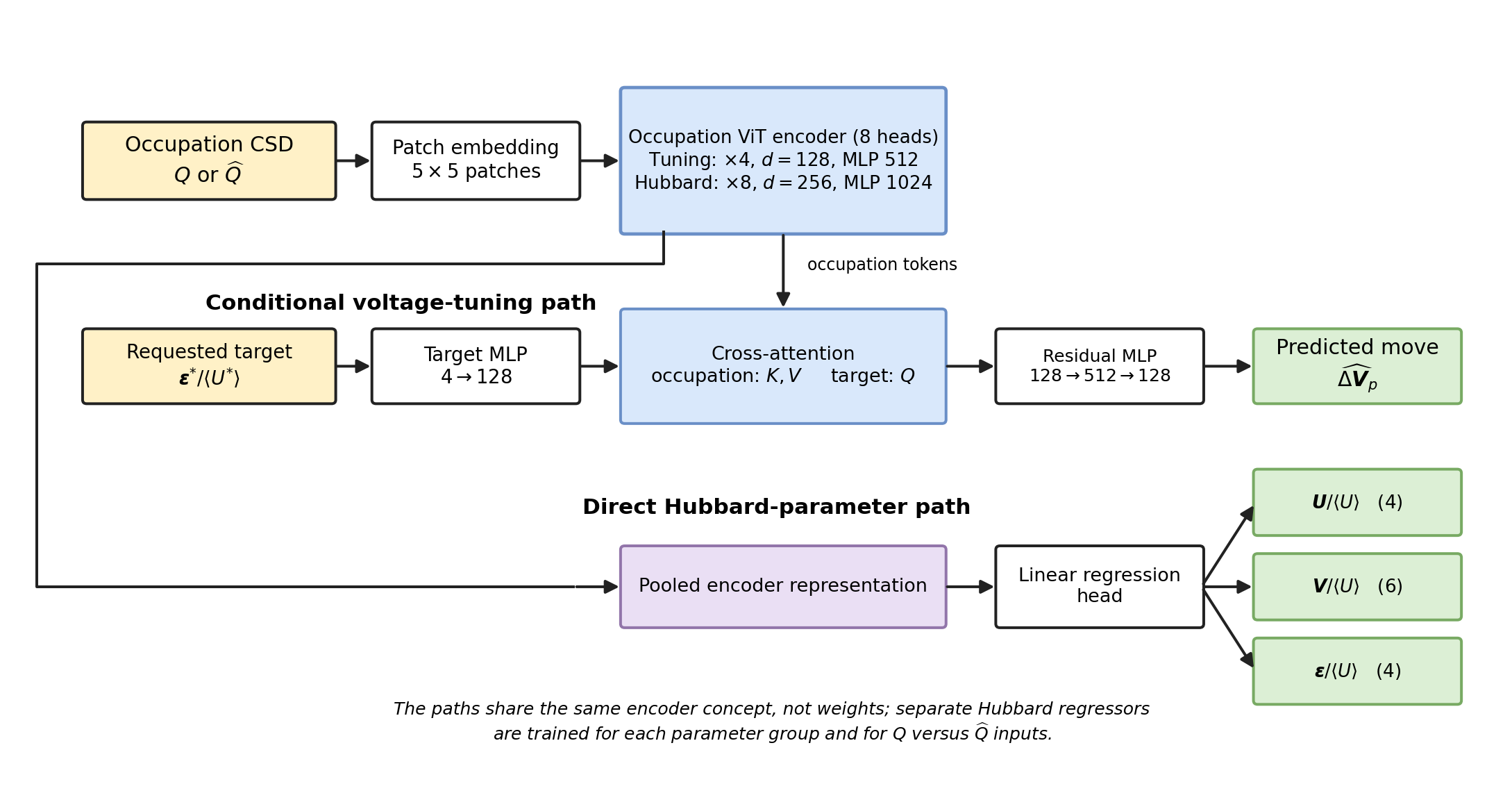}
\put(13.8,27.9){\makebox(0,0){\colorbox{targetbox}{\scriptsize $\boldsymbol y^*=\boldsymbol\epsilon^*/\langle U^*\rangle$}}}
\end{overpic}
\caption{Occupation-based tuning and Hubbard-parameter prediction. A vision transformer (ViT) encodes $5\times5$ patches of the occupation CSDs $Q$ or $\widehat Q$. For voltage tuning, cross-attention combines the occupation tokens with the requested $\boldsymbol y^*=\boldsymbol\epsilon^*/\langle U^*\rangle$, followed by a residual MLP that predicts the plunger-voltage adjustment $\widehat{\Delta\boldsymbol V}_p$.
For Hubbard parameter prediction, the pooled encoder representation is passed to a linear regression head to predict $U_i/\langle U\rangle$, $V_{ij}/\langle U\rangle$, and $\epsilon_i/\langle U\rangle$. Separate networks are trained for each parameter group and input type ($Q$ or $\widehat Q$). The two architectures use different encoder configurations and do not share weights.}
\label{fig:EpsilonFlow-NN}
\end{figure*}

The tuning network aims to tune the plunger voltages to reach a desired set of normalized onsite energies $\boldsymbol y^*$. At each tuning step $t$, it takes the occupation CSD $Q^{(t)}$ (or its reconstruction $\widehat Q^{(t)}$) and the target vector $\boldsymbol y^*$ as inputs and predicts a voltage adjustment $\widehat{\Delta\boldsymbol V}_p^{(t)}$,
\[
 F_{\rm Tuning}(Q^{(t)}(\boldsymbol V_p^{(t)}),\boldsymbol y^*)
 =\widehat{\Delta\boldsymbol V}_p^{(t)}.
\]
The plunger voltages are then updated according to
\begin{equation}
 \boldsymbol V_p^{(t+1)}
 =\boldsymbol V_p^{(t)}+\widehat{\Delta\boldsymbol V}_p^{(t)}.
 \label{eq:tuning-voltage-update}
\end{equation}
In subsequent steps, a new CSD is acquired at the updated setting, and the network predicts a new displacement from that setting. In practice, however, we train the network for only a single step; the previously described data mixture provides training examples for small steps.

The tuning network uses a conditional two-dimensional vision transformer (see Fig.~\ref{fig:EpsilonFlow-NN}). The three adjacent-pair occupation CSDs are concatenated along one spatial dimension to form a four-channel $90\times30$ image, which is divided into nonoverlapping $5\times5$ patches and processed by four transformer blocks. The resulting occupation tokens provide the keys and values for a cross-attention layer, while a separate multilayer perceptron (MLP) maps the target vector $\boldsymbol y^*$ to the query. The attention output is concatenated with the target vector and passed through a residual MLP, which predicts the four components of the voltage adjustment $\widehat{\Delta\boldsymbol V}_p$. Since the occupation encoding is independent of the requested target, it can be computed once and reused for multiple targets associated with the same device, reducing the computational cost of training.

Rather than training the network to reproduce a particular known voltage adjustment, we optimize it to reach the requested onsite energies. To this end, we use the voltage clouds introduced in Sec.~\ref{subsec:voltage_cloud}. For each training device, we sample configurations with finite charging parameters from the cloud, each providing a target $\boldsymbol{y}^*=\boldsymbol y_m=\boldsymbol\epsilon_m/\langle U_m\rangle$. Given the occupation CSD $Q$ (or $\widehat Q$) and this target, the network predicts a voltage adjustment from the current setting. We then use differentiable local interpolation of the normalized onsite energies in the voltage cloud to estimate $\widehat{\boldsymbol y}$ at the proposed voltage setting $\boldsymbol V_p^{(t+1)}$. The training loss is defined as
\begin{equation}
 \mathcal L_{\epsilon}
 =\frac{1}{4}\sum_{i=1}^4 h_{\delta}\!\left(\widehat y_i(\boldsymbol V_p^{(t+1)})-y_{m,i}\right),
 \label{eq:flow-energy-loss}
\end{equation}
where $h_{\delta}$ is the Huber loss with $\delta=0.35$. In this way, the network is trained to produce the desired effective onsite energies without requiring a unique voltage solution for each target.

In addition to voltage tuning, we use the occupation CSDs to predict the effective charging parameters introduced in Sec.~\ref{sec:model}. The goal is to extract a compact description of the underlying system in terms of effective onsite energies and interactions, which characterize its electrostatic behavior within an extended Hubbard model. For this task, we use a vision transformer with eight blocks, an embedding dimension of 256, eight attention heads, and a hidden MLP dimension of 1024 (see again Fig.~\ref{fig:EpsilonFlow-NN}). Unlike the tuning network, the transformer output is passed directly to a linear regression head, without a target query or cross-attention. Separate networks predict the four $U_i/\langle U\rangle$, six $V_{ij}/\langle U\rangle$, and four $\epsilon_i/\langle U\rangle$ values. Each network is trained using either the exact occupations $Q$ or their reconstructions $\widehat Q$ as inputs, with mean-squared error as the loss function. The occupation, tuning, and individual Hubbard networks have approximately $25.1$, $2.37$, and $8.5$ million trainable parameters, respectively.

\section{Results}
\label{sec:results}

\subsection{Occupation prediction}
\label{subsec:results_occupation}

We first investigate how accurately the occupation-reconstruction network (see Fig.~\ref{fig:sensor-occupation-NN}) can recover charge occupations from noisy sensor CSDs. Throughout, the per-site occupation fidelity is the fraction of all (dot, voltage point) pairs in the scans for which the predicted class equals the true class. An important complication is that the charge islands identified by QDFlow do not always correspond to separate nominal dots. When a charge island disappears, its nominal site is assigned zero occupation. When neighboring dots merge, however, their individual occupations are no longer separately defined. Of the test CSDs, $99.9\%$ contain at least one point with a missing dot and $11.3\%$ contain at least one point with merged dots. In the following, we consider two approaches to handling merged regions in the occupation reconstruction.

\begin{figure}[tb]
\centering
\includegraphics[width=\linewidth]{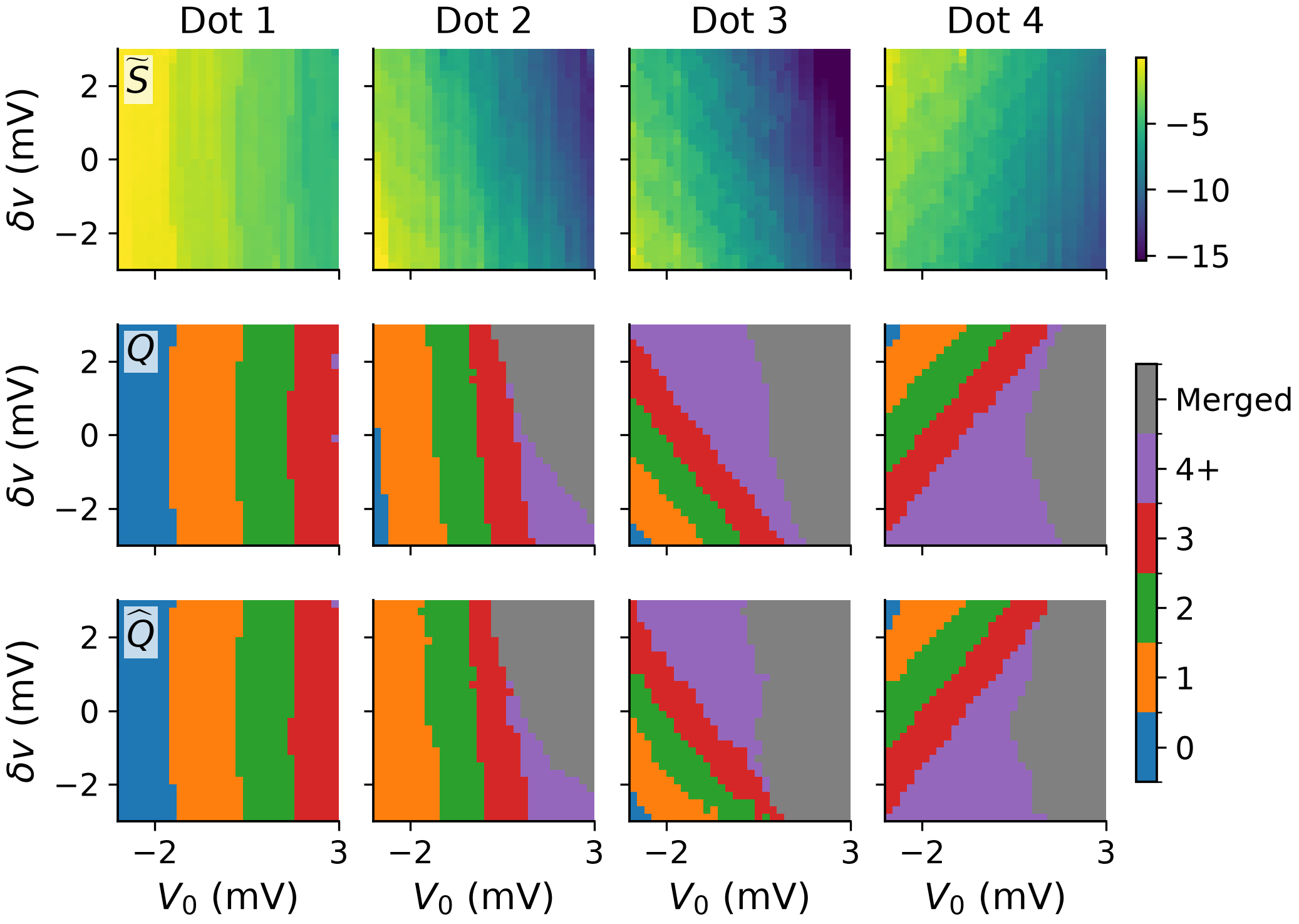}
\caption{Example of occupation reconstruction using the merged-class model. The first row shows the noisy sensor responses $\widetilde S$, while the second (third) row shows the corresponding true (reconstructed) occupations $Q$ ($\widehat Q$). The four columns correspond to the nominal dot positions 1--4. Here, the differential detuning $\delta v$ is applied to dots 3 and 4. Gray indicates regions where neighboring dots are merged into a common charge island. The reconstruction fidelity for this example is 93.1\%. For comparison, the corresponding result for the standard model is shown in Fig.~\ref{fig:standard-occupation-fig4}.}
\label{fig:paper-occupation-merged-example}
\end{figure}

In the first approach, which we refer to as the merged-class model, an additional occupation class is assigned to all nominal sites belonging to a merged island. This avoids assigning the island's total charge to an individual dot, but loses information about the total occupation. The merged-class model reaches $97.25\%$ overall occupation fidelity on the test set, with Fig.~\ref{fig:paper-occupation-merged-example} showing a representative reconstruction for a difficult case. The network identifies the charge sectors while distinguishing regions where neighboring dots merge. Importantly, it reconstructs the absolute occupation classes of separately resolved dots even when no recognizable zero-occupation reference is visible in the CSD. This goes beyond identifying charge transitions and allows target configurations, such as one electron per dot, to be identified directly.

\begin{figure}[tb]
\centering
\includegraphics[width=\linewidth]{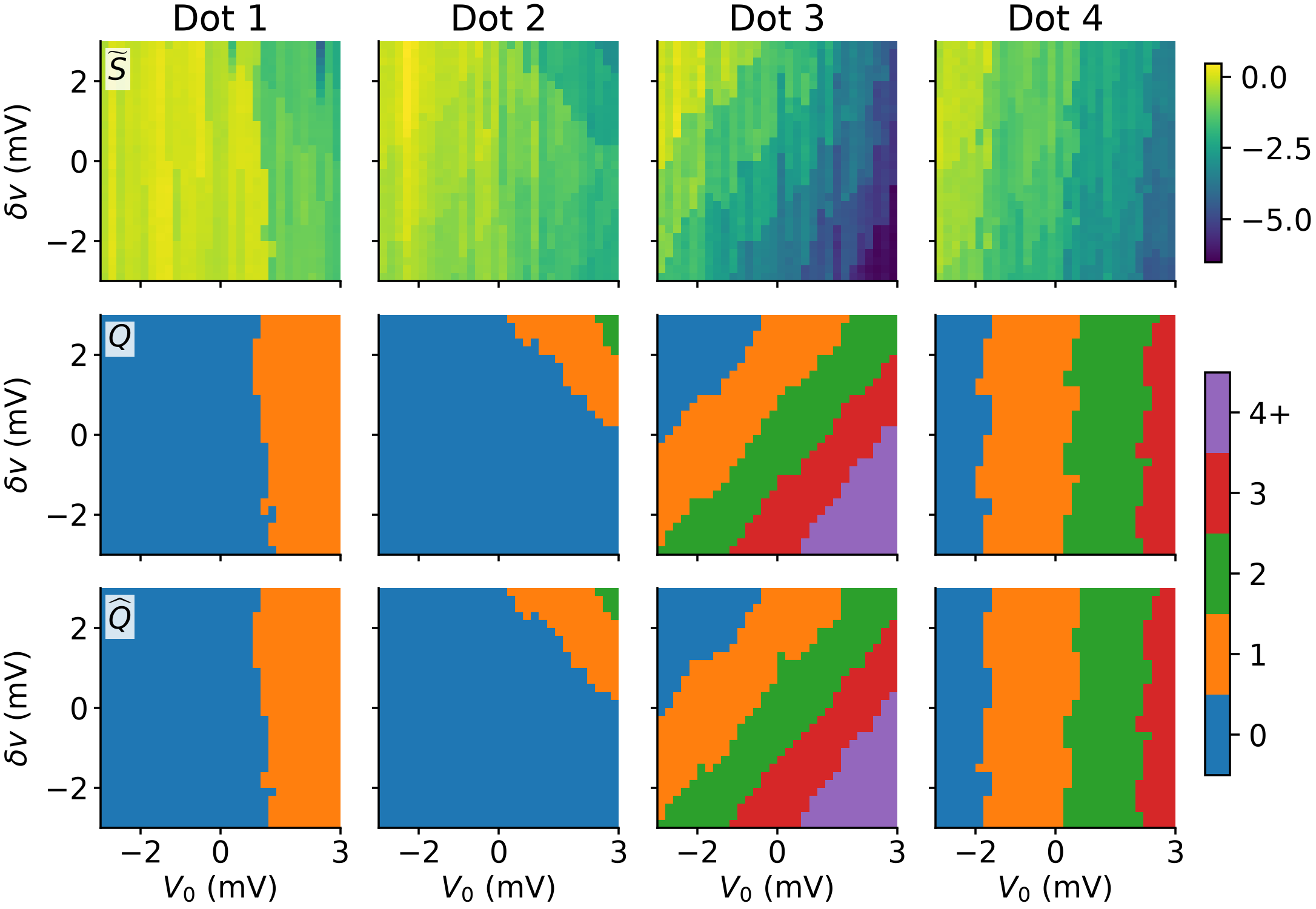}
\caption{Example of occupation reconstruction using the standard model. The first row shows the noisy sensor responses $\widetilde S$, while the second (third) row shows the corresponding true (reconstructed) occupations $Q$ ($\widehat Q$). The four columns correspond to the nominal dot positions 1--4. Here, the differential detuning $\delta v$ is applied to dots 2 and 3. The reconstruction fidelity for this example is $98.7\%$.}
\label{fig:paper-occupation-reconstruction}
\end{figure}

In the second approach, which we refer to as the standard model, we retain QDFlow's default convention for handling merged islands. Within this convention, QDFlow assigns the total charge to the leftmost nominal site and zero to the remaining sites. For example, a pair of dots may change from $[2,2]$ to $[4,0]$ upon merging, without changing its total charge. Here, the zero is a bookkeeping convention rather than an independently empty dot. The total charge is then grouped into the same occupation classes used elsewhere in the CSD, preserving charge information up to the $4+$ grouping. This makes the standard representation better suited for subsequent charging-parameter prediction and voltage tuning. The standard model reaches $97.56\%$ per-site occupation fidelity on the test set, with Fig.~\ref{fig:paper-occupation-reconstruction} showing a representative reconstruction. Unless stated otherwise, all subsequent results are obtained using the standard model.

We also examine the robustness of occupation reconstruction to increased measurement noise. Multiplying the noise amplitudes by factors of $2$, $10$, and $100$ reduces the prediction fidelity to $92.5\%$, $50.7\%$, and $43.7\%$, respectively, see Fig.~\ref{fig:occupation-noise}. Furthermore, since experimental sensor gains and offsets may be unknown, we also test random variations in these quantities. Normalizing each sensor map removes the effect of random gains and offsets, leaving the per-site fidelity unchanged at $97.56\%$ (Appendix~\ref{app:physical-model}).

\begin{figure}[!tbp]
\centering
\includegraphics[width=0.85\linewidth]{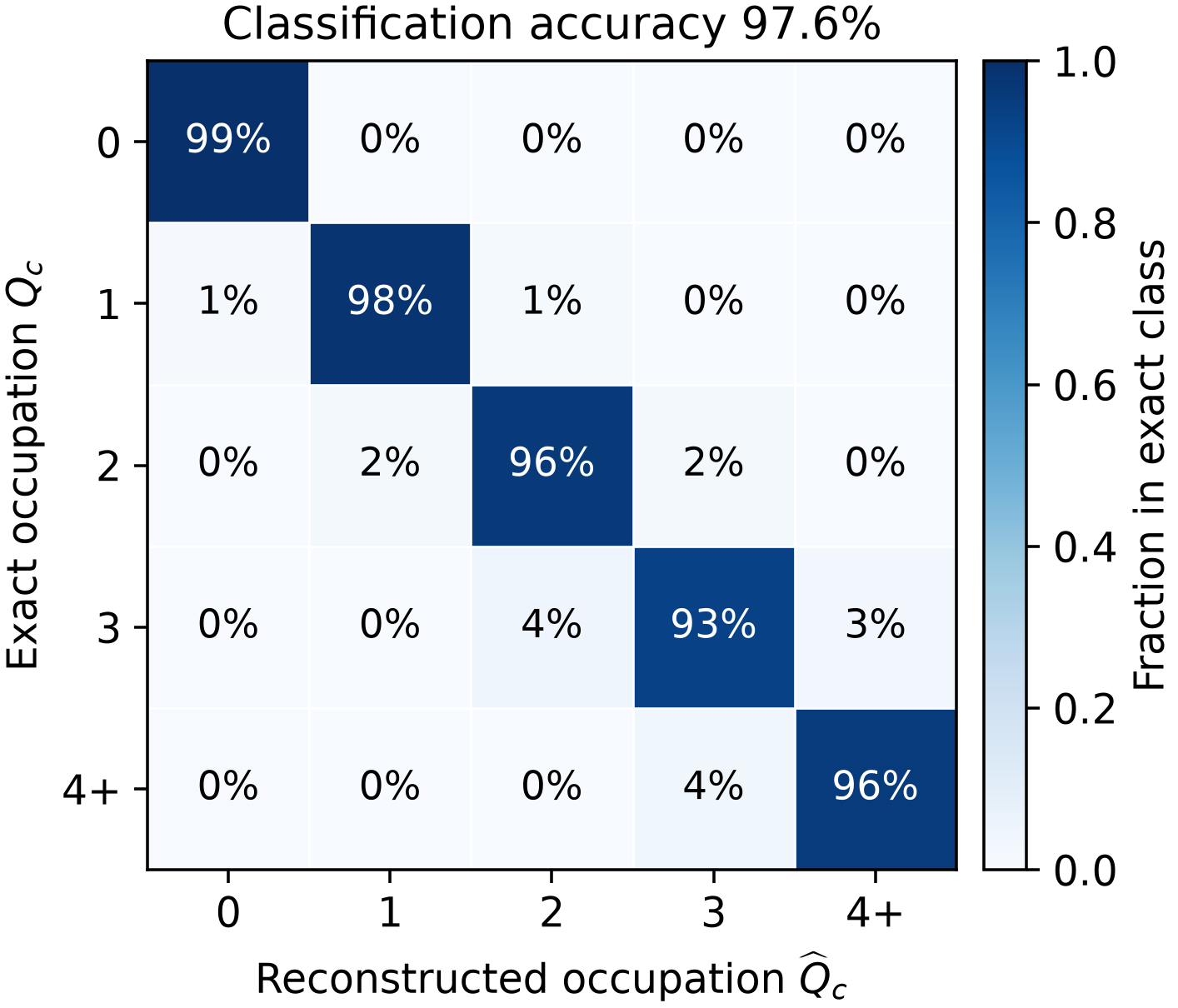}
\par\medskip
\caption{Occupation classification performance of the standard model on the test set. Rows correspond to the true occupation classes $Q_c$, while columns correspond to the reconstructed classes $\widehat Q_c$. Each row is normalized independently, such that diagonal entries indicate the fraction of correctly classified occupations within a class, while off-diagonal entries indicate misclassifications. The overall classification accuracy is $97.6\%$.}
\label{fig:paper-occupation-output-comparison}
\end{figure}

To examine the reconstruction accuracy across different charge sectors, we calculate the confusion matrix shown in Fig.~\ref{fig:paper-occupation-output-comparison} for the standard model. Here, each row is normalized independently, such that diagonal entries indicate the fraction of correctly classified occupations within a class, while off-diagonal entries indicate misclassifications. The correct classification rates range from $93\%$ to $99\%$ across all five occupation classes, demonstrating that the high overall fidelity is not dominated by a particular charge sector. Most misclassifications occur between neighboring occupation classes. For maps containing transitions in both $Q$ and $\widehat Q$, the mean distance from a true transition point to the nearest reconstructed transition is $0.21$ pixels, with $97.7\%$ of true transition points lying within one pixel of a reconstructed transition.

For each device, our network reconstructs the occupations of all four dots as functions of the three neighboring-pair voltage scans, yielding a total of 12 occupation maps. However, each scan directly detunes only two neighboring dots, raising the question of whether reconstructing the occupations of the other two dots compromises the accuracy on the scanned pair. To investigate this, we compare our standard four-output model with a two-output variant that predicts only the occupations of the two scanned dots, yielding six occupation maps per device instead of twelve. Both models retain all four sensor signals as inputs. Evaluating both models on the scanned pairs, the four-output model achieves $97.46\%$ per-site fidelity and $95.11\%$ fidelity when both occupations must be correct, compared with $97.77\%$ and $95.74\%$ for the two-output variant. These scores include empty and merged regions. The improvements of only $0.32$ and $0.63$ percentage points indicate that reconstructing the additional occupation maps incurs only a modest accuracy penalty, while providing information about all four dots from the same voltage scan.

\begin{figure}[!tbp]
\centering
\includegraphics[width=\linewidth]{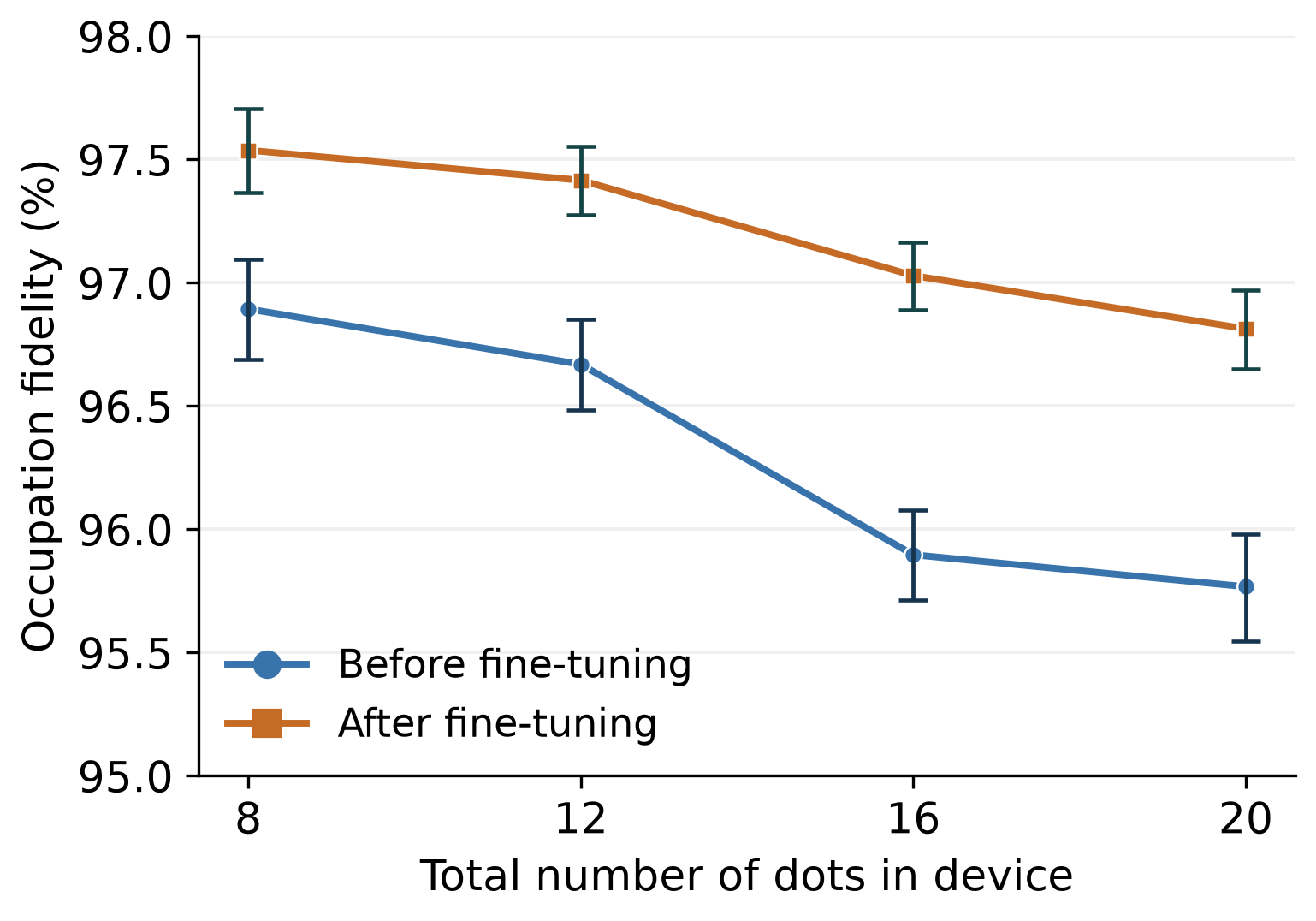}
\caption{Occupation-reconstruction fidelity for nonoverlapping four-dot windows in linear arrays containing 8--20 dots. Error bars show $95\%$ confidence intervals obtained by bootstrapping whole devices. The two curves compare the original network trained on four-dot devices with a single network fine-tuned across different array sizes. For each window, the network predicts the occupations of the four corresponding dots using only the CSD data from the four associated charge sensors as input.}
\label{fig:occupation-scaling}
\end{figure}

Finally, we investigate whether occupation reconstruction remains effective when the four-dot region is embedded in a larger quantum-dot array. To this end, we simulate linear arrays containing 8, 12, 16, and 20 dots and apply the network separately to consecutive, nonoverlapping four-dot windows within each array. We fine-tuned a single network on 8,000 simulated devices: 3,504 with 4 dots, 1,752 with 8 dots, 1,168 with 12 dots, 876 with 16 dots, and 700 with 20 dots. This yields approximately 3,500 training windows for each array size.
We tested both networks on 1,000 new devices at each size, giving 1,000, 2,000, 3,000, 4,000, and 5,000 four-dot windows, respectively. For a given window, the network receives CSD data from the four associated charge sensors and reconstructs the occupations of those same four dots. Although no sensor data from outside the window are provided, the surrounding dots remain part of the simulated device and influence its electrostatics. We note that $V_0$ only shifts the 4 dots within the block. On the 8-, 12-, 16-, and 20-dot test devices, the original four-dot network achieves per-site occupation fidelities of $96.89\%$, $96.67\%$, $95.90\%$, and $95.77\%$, respectively. Fine-tuning raises these fidelities to $97.54\%$, $97.41\%$, $97.03\%$, and $96.81\%$, see Fig.~\ref{fig:occupation-scaling}.
These results suggest that occupation reconstruction can be extended to larger arrays by applying the network to local four-dot windows, without requiring sensor data from the entire device.

\subsection{Hubbard-parameter prediction}
In our previous work, we inferred disordered Hubbard parameters from neighboring-pair occupation CSDs generated directly from Hubbard models \cite{taylor2025neural,taylor2026large,taylor2026predicting}. Here, we investigate whether this approach can be extended to the more realistic electrostatic description provided by QDFlow, and in particular whether the parameters can still be inferred accurately from occupations reconstructed from noisy sensor data.

\begin{figure}[!tbp]
\centering
\includegraphics[width=0.99\linewidth]{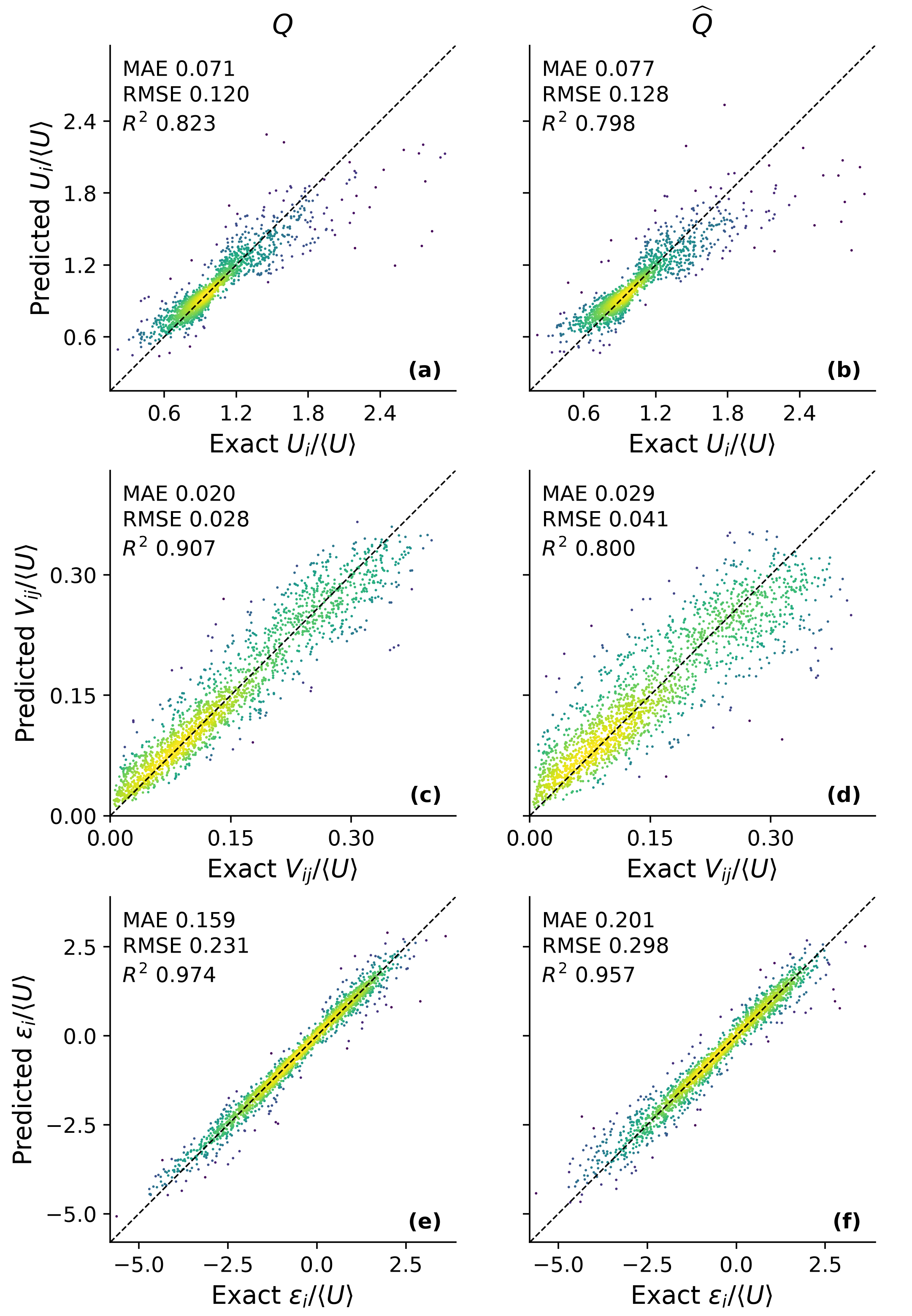}
\caption{Prediction of normalized effective Hubbard parameters at the reference gate-voltage configuration $\boldsymbol V_{\rm ref}$ for 1,000 test devices. The left (right) column shows predictions obtained using exact occupation CSDs $Q$ (reconstructed occupations $\widehat Q$) as inputs. From top to bottom, the rows compare predicted and exact onsite charging interactions $U_i/\langle U\rangle$, all six $V_{ij}/\langle U\rangle$, and $\epsilon_i/\langle U\rangle$. Dashed lines indicate perfect agreement, and each panel reports MAE, RMSE, and $R^2$.}
\label{fig:paper-hubbard-scatter}
\end{figure}

To this end, we use the direct-regression network pathway illustrated in Fig.~\ref{fig:EpsilonFlow-NN} to predict the four onsite interactions $U_i/\langle U\rangle$, all six interdot interactions $V_{ij}/\langle U\rangle$, and the four onsite energies $\epsilon_i/\langle U\rangle$ at the reference plunger setting $\boldsymbol V_p=\boldsymbol 0$. We train separate networks using either the exact occupation CSDs $Q$ or their reconstructions $\widehat Q$, employing QDFlow's default labeling convention for merged dots. Figure~\ref{fig:paper-hubbard-scatter} compares the predicted and exact charging parameters for both types of input. Replacing $Q$ with $\widehat Q$ changes the coefficient of determination $R^2$ from $0.823$ to $0.798$ for $U_i/\langle U\rangle$, from $0.907$ to $0.800$ for $V_{ij}/\langle U\rangle$, and from $0.974$ to $0.957$ for $\epsilon_i/\langle U\rangle$. The prediction of onsite energies and interactions is relatively robust to occupation-reconstruction errors, while the interdot interactions show a more noticeable reduction in accuracy.

At the reference setting $\boldsymbol V_p=\boldsymbol 0$, the median $\langle U\rangle$ across the 1,000 test devices is $0.161$~meV. At this setting, QDFlow resolves fewer than four separate charge islands for $78.2\%$ of the devices, requiring the parameter-extrapolation procedure described in Appendix~\ref{app:physical-model}. To assess the prediction accuracy without this extrapolation, we also evaluate the remaining 218 devices with four resolved islands separately. For these devices, the RMSEs of the normalized $U_i$, $V_{ij}$, and $\epsilon_i$ are $(0.096,0.025,0.245)$ using $Q$ and $(0.097,0.039,0.373)$ using $\widehat Q$, respectively. Since the reference charging parameters for these devices are obtained directly from QDFlow without extrapolation, this subset provides a particularly clear benchmark for assessing prediction accuracy. Together, these results demonstrate that effective charging parameters can be inferred from simulated noisy sensor measurements, extending our previous approach beyond idealized Hubbard-model simulations.

\begin{figure}[!tp]
\centering
\includegraphics[width=\linewidth]{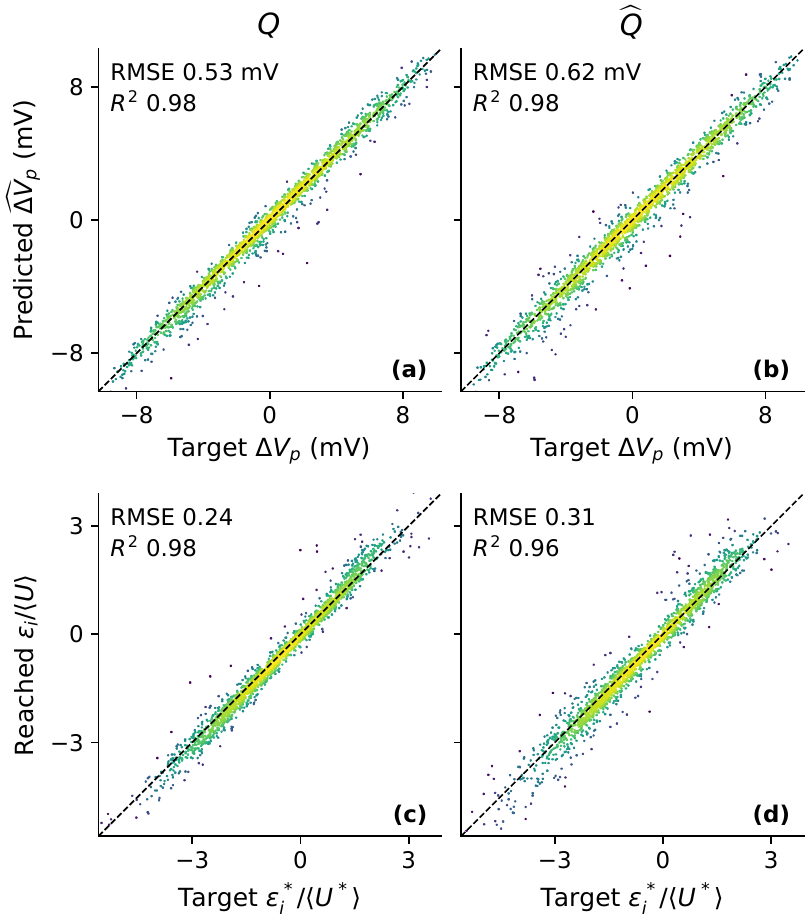}
\caption{One-step voltage tuning on 1,000 test devices with four targets each using exact occupation CSDs $Q$ (left column) and reconstructed occupations $\widehat Q$ (right column). The upper row compares the predicted plunger-voltage adjustments with those corresponding to the target configurations. The lower row compares the normalized onsite energies reached after these adjustments with the requested target values. The reached onsite energies are calculated directly with QDFlow at the updated gate-voltage settings. Dashed lines indicate perfect agreement, and each panel reports RMSE and $R^2$.}
\label{fig:paper-flow-one-step}
\end{figure}

\begin{figure*}[!tp]
\centering
\begin{minipage}[c]{0.30\textwidth}
\includegraphics[width=\linewidth]{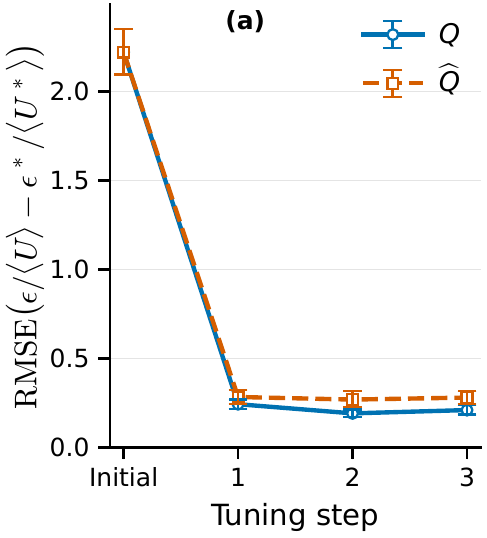}
\end{minipage}\hfill
\begin{minipage}[c]{0.64\textwidth}
\includegraphics[width=\linewidth]{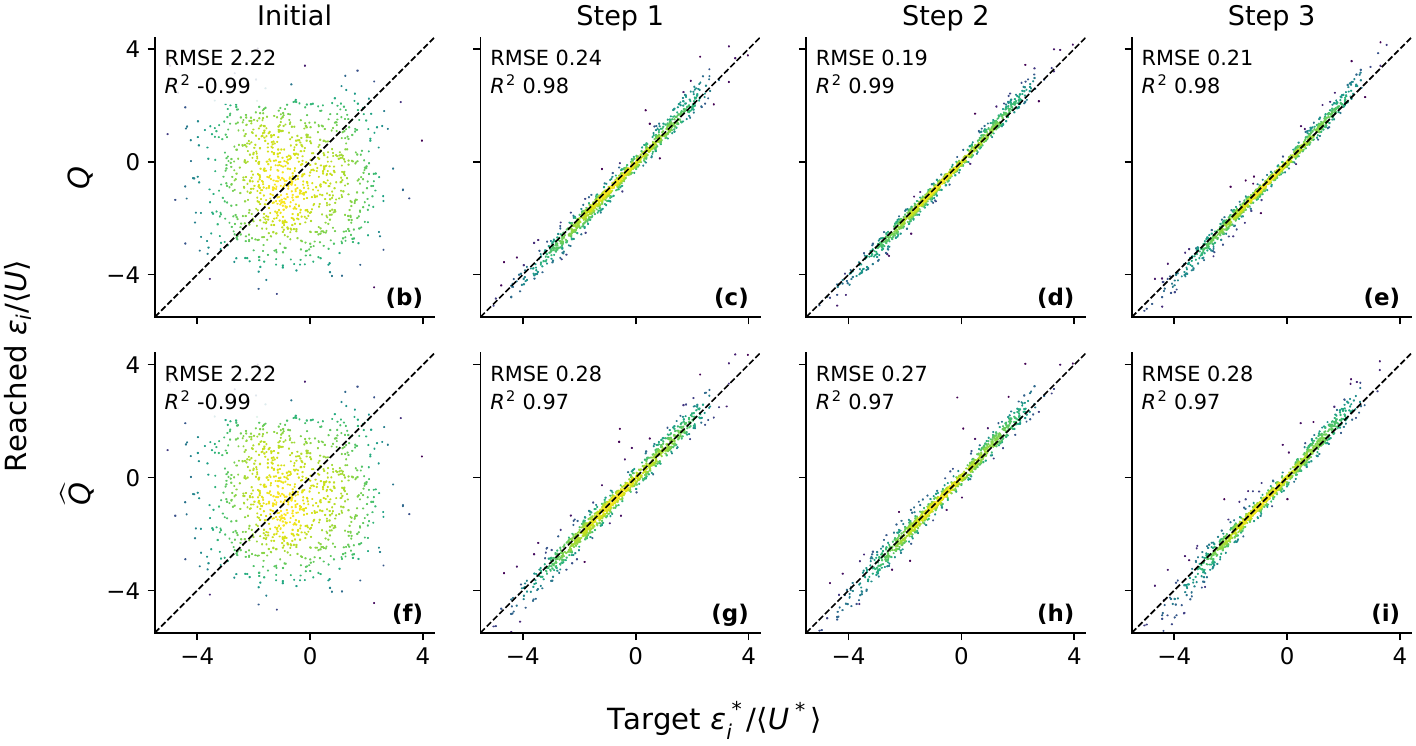}
\end{minipage}
\caption{Iterative voltage tuning over three consecutive steps on 256 simulated devices, with energies calculated at each updated setting. (a) RMSE between the reached and target normalized onsite energies, using exact occupation CSDs $Q$ and reconstructed occupations $\widehat Q$. Error bars indicate $95\%$ confidence intervals obtained from paired-device bootstrapping. (b)--(i) Comparison of reached and target normalized onsite energies for the same devices. The columns correspond to the initial configuration and tuning steps 1--3, while the upper and lower rows show results using $Q$ and $\widehat Q$, respectively. Dashed lines indicate perfect agreement. Most of the reduction in tuning error occurs in the first step, with smaller changes during subsequent updates.}
\label{fig:paper-flow-results}
\end{figure*}

\subsection{Tuning}

Finally, we investigate how effectively the tuning network illustrated in Fig.~\ref{fig:EpsilonFlow-NN} can reach a desired set of normalized onsite energies $\boldsymbol y^*$ using either exact occupation CSDs $Q$ or their reconstructions $\widehat Q$ from noisy sensor data. We first examine the voltage adjustments predicted by the network, shown in the upper row of Fig.~\ref{fig:paper-flow-one-step}. Although the network is trained to minimize the deviation from the target onsite energies rather than to reproduce specific voltage adjustments, its predictions agree closely with the displacements corresponding to the sampled target configurations. The corresponding RMSEs are $0.532$ and $0.619$~mV, with $R^2=0.983$ and $0.977$ for $Q$ and $\widehat Q$, respectively. Since different voltage configurations can in principle produce the same normalized onsite energies, this agreement is not guaranteed by the training objective.

More importantly, the resulting voltage adjustments bring the normalized onsite energies close to their requested targets, as shown in the lower row of Fig.~\ref{fig:paper-flow-one-step}. The corresponding RMSEs are $0.241$ and $0.309$, with $R^2=0.975$ and $0.959$ for $Q$ and $\widehat Q$, respectively. The relatively small difference demonstrates that occupation-reconstruction errors have only a modest effect on the tuning accuracy.

We next investigate whether the network, trained on individual voltage adjustments, can also be applied iteratively. To this end, we perform three consecutive tuning steps on a set of 256 newly generated devices. As shown in Fig.~\ref{fig:paper-flow-results}(b)--(i), the initially scattered normalized onsite energies become strongly aligned with their targets after just one step. The initial RMSE is $2.221$ for both inputs. After steps one through three, the RMSEs are $0.243$, $0.191$, and $0.210$ for $Q$, and $0.283$, $0.269$, and $0.280$ for $\widehat Q$. Most of the correction is achieved in the first step, while the residual error does not decrease systematically with subsequent iterations. After the first update it is close to the RMSE with which $\epsilon_i/\langle U\rangle$ is inferred from occupation CSDs in Fig.~\ref{fig:paper-hubbard-scatter}, namely $0.231$ for $Q$ and $0.298$ for $\widehat Q$.

We find that including training examples requiring only small voltage adjustments is important for stable iterative tuning. Without these examples, successive updates tended to overshoot the target, whereas including them allows the network to make smaller corrections once the device is already close to the desired configuration. Overall, our results demonstrate that a network trained on individual voltage adjustments can successfully perform iterative tuning, with most of the correction achieved in the first step. Importantly, this remains possible when using occupations reconstructed from noisy sensor data rather than exact occupation CSDs.

We also test whether the tuning procedure can reliably reach a selected charge configuration. In a separate test on 256 devices with randomly selected targets, the final occupations of all four dots match the target configurations after three tuning steps in $78.9\%$ of cases using $Q$ and $67.2\%$ using $\widehat Q$. When targeting a voltage configuration near the center of the $(1,1,1,1)$ charge sector, estimated from QDFlow charge transitions along each plunger axis, both approaches reach the desired occupation configuration for all 256 devices.

\section{Conclusion}
\label{sec:conclusion}

We have developed a machine-learning framework that uses noisy charge-sensor measurements to reconstruct charge occupations, infer effective charging parameters, and determine plunger-voltage adjustments in simulated quantum-dot arrays. Our occupation-reconstruction network identifies absolute charge occupations from noisy, overlapping sensor responses simulated with QDFlow, achieving a classification accuracy of $97.56\%$ on the test set. Importantly, the network reconstructs individual charge sectors rather than merely detecting charge transitions, even when no recognizable zero-occupation reference is present. We further demonstrate that the approach can be applied to local four-dot windows in larger arrays containing up to 20 dots, maintaining reconstruction fidelities above $95\%$ after fine-tuning.

We further use the occupation CSDs as inputs to separate networks for effective charging-parameter prediction and voltage tuning. For charging-parameter prediction, we demonstrate that onsite energies and charging interactions can be inferred from reconstructed occupations with only a modest reduction in accuracy compared with exact occupations. For voltage tuning, we show that the network can predict plunger-voltage adjustments that bring the normalized onsite energies toward specified targets. Applying the tuning network iteratively, we achieve most of the correction in a single step, with subsequent updates providing further refinement. Importantly, the tuning performance remains robust when using reconstructed rather than exact occupations.

Together, these results provide a theoretical demonstration of a machine-learning pipeline for quantum-dot array characterization and tuning using realistically simulated charge-sensor measurements. Several directions could further broaden the scope of this approach. The underlying device model could be extended by incorporating quantum-mechanical effects such as coherent tunneling, while including barrier gates in the tuning procedure would provide control over additional device parameters. Finally, an important goal is to extend the full characterization and tuning framework to larger quantum-dot arrays, which we plan to address in future work.

\section*{Acknowledgments}
This work was supported by the Laboratory for Physical Sciences through the Condensed Matter Theory Center. The authors take full responsibility for the work, which received AI assistance from both Anthropic Claude Fable 5 and OpenAI's Astra (via Codex).

\bibliography{mainbib}

\begin{thebibliography}{22}%
\makeatletter
\providecommand \@ifxundefined [1]{%
 \@ifx{#1\undefined}
}%
\providecommand \@ifnum [1]{%
 \ifnum #1\expandafter \@firstoftwo
 \else \expandafter \@secondoftwo
 \fi
}%
\providecommand \@ifx [1]{%
 \ifx #1\expandafter \@firstoftwo
 \else \expandafter \@secondoftwo
 \fi
}%
\providecommand \natexlab [1]{#1}%
\providecommand \enquote  [1]{``#1''}%
\providecommand \bibnamefont  [1]{#1}%
\providecommand \bibfnamefont [1]{#1}%
\providecommand \citenamefont [1]{#1}%
\providecommand \href@noop [0]{\@secondoftwo}%
\providecommand \href [0]{\begingroup \@sanitize@url \@href}%
\providecommand \@href[1]{\@@startlink{#1}\@@href}%
\providecommand \@@href[1]{\endgroup#1\@@endlink}%
\providecommand \@sanitize@url [0]{\catcode `\\12\catcode `\$12\catcode
  `\&12\catcode `\#12\catcode `\^12\catcode `\_12\catcode `\%12\relax}%
\providecommand \@@startlink[1]{}%
\providecommand \@@endlink[0]{}%
\providecommand \url  [0]{\begingroup\@sanitize@url \@url }%
\providecommand \@url [1]{\endgroup\@href {#1}{\urlprefix }}%
\providecommand \urlprefix  [0]{URL }%
\providecommand \Eprint [0]{\href }%
\providecommand \doibase [0]{https://doi.org/}%
\providecommand \selectlanguage [0]{\@gobble}%
\providecommand \bibinfo  [0]{\@secondoftwo}%
\providecommand \bibfield  [0]{\@secondoftwo}%
\providecommand \translation [1]{[#1]}%
\providecommand \BibitemOpen [0]{}%
\providecommand \bibitemStop [0]{}%
\providecommand \bibitemNoStop [0]{.\EOS\space}%
\providecommand \EOS [0]{\spacefactor3000\relax}%
\providecommand \BibitemShut  [1]{\csname bibitem#1\endcsname}%
\let\auto@bib@innerbib\@empty
\bibitem [{\citenamefont {Burkard}\ \emph {et~al.}(2023)\citenamefont
  {Burkard}, \citenamefont {Ladd}, \citenamefont {Pan}, \citenamefont
  {Nichol},\ and\ \citenamefont {Petta}}]{burkard2023semiconductor}%
  \BibitemOpen
  \bibfield  {author} {\bibinfo {author} {\bibfnamefont {G.}~\bibnamefont
  {Burkard}}, \bibinfo {author} {\bibfnamefont {T.~D.}\ \bibnamefont {Ladd}},
  \bibinfo {author} {\bibfnamefont {A.}~\bibnamefont {Pan}}, \bibinfo {author}
  {\bibfnamefont {J.~M.}\ \bibnamefont {Nichol}},\ and\ \bibinfo {author}
  {\bibfnamefont {J.~R.}\ \bibnamefont {Petta}},\ }\bibfield  {title} {\bibinfo
  {title} {Semiconductor spin qubits},\ }\href
  {https://journals.aps.org/rmp/abstract/10.1103/RevModPhys.95.025003}
  {\bibfield  {journal} {\bibinfo  {journal} {Rev. Mod. Phys.}\ }\textbf
  {\bibinfo {volume} {95}},\ \bibinfo {pages} {025003} (\bibinfo {year}
  {2023})}\BibitemShut {NoStop}%
\bibitem [{\citenamefont {Zwolak}\ and\ \citenamefont
  {Taylor}(2023)}]{zwolak2023colloquium}%
  \BibitemOpen
  \bibfield  {author} {\bibinfo {author} {\bibfnamefont {J.~P.}\ \bibnamefont
  {Zwolak}}\ and\ \bibinfo {author} {\bibfnamefont {J.~M.}\ \bibnamefont
  {Taylor}},\ }\bibfield  {title} {\bibinfo {title} {Colloquium: Advances in
  automation of quantum dot devices control},\ }\href
  {https://journals.aps.org/rmp/abstract/10.1103/RevModPhys.95.011006}
  {\bibfield  {journal} {\bibinfo  {journal} {Rev. Mod. Phys.}\ }\textbf
  {\bibinfo {volume} {95}},\ \bibinfo {pages} {011006} (\bibinfo {year}
  {2023})}\BibitemShut {NoStop}%
\bibitem [{\citenamefont {Zwolak}\ and\ \citenamefont
  {Sigillito}(2026)}]{zwolak2026perspective}%
  \BibitemOpen
  \bibfield  {author} {\bibinfo {author} {\bibfnamefont {J.~P.}\ \bibnamefont
  {Zwolak}}\ and\ \bibinfo {author} {\bibfnamefont {A.}~\bibnamefont
  {Sigillito}},\ }\bibfield  {title} {\bibinfo {title} {Overcoming
  configuration bottleneck: Modular pathways to stable semiconductor spin-qubit
  arrays},\ }\href {https://doi.org/10.1063/5.0349472} {\bibfield  {journal}
  {\bibinfo  {journal} {Appl. Phys. Lett.}\ }\textbf {\bibinfo {volume}
  {129}},\ \bibinfo {pages} {200501} (\bibinfo {year} {2026})}\BibitemShut
  {NoStop}%
\bibitem [{\citenamefont {Kalantre}\ \emph {et~al.}(2019)\citenamefont
  {Kalantre}, \citenamefont {Zwolak}, \citenamefont {Ragole}, \citenamefont
  {Wu}, \citenamefont {Zimmerman}, \citenamefont {Stewart},\ and\ \citenamefont
  {Taylor}}]{kalantre2019machine}%
  \BibitemOpen
  \bibfield  {author} {\bibinfo {author} {\bibfnamefont {S.~S.}\ \bibnamefont
  {Kalantre}}, \bibinfo {author} {\bibfnamefont {J.~P.}\ \bibnamefont
  {Zwolak}}, \bibinfo {author} {\bibfnamefont {S.}~\bibnamefont {Ragole}},
  \bibinfo {author} {\bibfnamefont {X.}~\bibnamefont {Wu}}, \bibinfo {author}
  {\bibfnamefont {N.~M.}\ \bibnamefont {Zimmerman}}, \bibinfo {author}
  {\bibfnamefont {M.~D.}\ \bibnamefont {Stewart}},\ and\ \bibinfo {author}
  {\bibfnamefont {J.~M.}\ \bibnamefont {Taylor}},\ }\bibfield  {title}
  {\bibinfo {title} {Machine learning techniques for state recognition and
  auto-tuning in quantum dots},\ }\href
  {https://doi.org/10.1038/s41534-018-0118-7} {\bibfield  {journal} {\bibinfo
  {journal} {npj Quantum Inf.}\ }\textbf {\bibinfo {volume} {5}},\ \bibinfo
  {pages} {6} (\bibinfo {year} {2019})}\BibitemShut {NoStop}%
\bibitem [{\citenamefont {Durrer}\ \emph {et~al.}(2020)\citenamefont {Durrer},
  \citenamefont {Kratochwil}, \citenamefont {Koski}, \citenamefont {Landig},
  \citenamefont {Reichl}, \citenamefont {Wegscheider}, \citenamefont {Ihn},\
  and\ \citenamefont {Greplova}}]{durrer2020automated}%
  \BibitemOpen
  \bibfield  {author} {\bibinfo {author} {\bibfnamefont {R.}~\bibnamefont
  {Durrer}}, \bibinfo {author} {\bibfnamefont {B.}~\bibnamefont {Kratochwil}},
  \bibinfo {author} {\bibfnamefont {J.~V.}\ \bibnamefont {Koski}}, \bibinfo
  {author} {\bibfnamefont {A.~J.}\ \bibnamefont {Landig}}, \bibinfo {author}
  {\bibfnamefont {C.}~\bibnamefont {Reichl}}, \bibinfo {author} {\bibfnamefont
  {W.}~\bibnamefont {Wegscheider}}, \bibinfo {author} {\bibfnamefont
  {T.}~\bibnamefont {Ihn}},\ and\ \bibinfo {author} {\bibfnamefont
  {E.}~\bibnamefont {Greplova}},\ }\bibfield  {title} {\bibinfo {title}
  {Automated tuning of double quantum dots into specific charge states using
  neural networks},\ }\href
  {https://journals.aps.org/prapplied/abstract/10.1103/PhysRevApplied.13.054019}
  {\bibfield  {journal} {\bibinfo  {journal} {Phys. Rev. Appl.}\ }\textbf
  {\bibinfo {volume} {13}},\ \bibinfo {pages} {054019} (\bibinfo {year}
  {2020})}\BibitemShut {NoStop}%
\bibitem [{\citenamefont {Zwolak}\ \emph {et~al.}(2020)\citenamefont {Zwolak},
  \citenamefont {McJunkin}, \citenamefont {Kalantre}, \citenamefont {Dodson},
  \citenamefont {MacQuarrie}, \citenamefont {Savage}, \citenamefont {Lagally},
  \citenamefont {Coppersmith}, \citenamefont {Eriksson},\ and\ \citenamefont
  {Taylor}}]{zwolak2020autotuning}%
  \BibitemOpen
  \bibfield  {author} {\bibinfo {author} {\bibfnamefont {J.~P.}\ \bibnamefont
  {Zwolak}}, \bibinfo {author} {\bibfnamefont {T.}~\bibnamefont {McJunkin}},
  \bibinfo {author} {\bibfnamefont {S.~S.}\ \bibnamefont {Kalantre}}, \bibinfo
  {author} {\bibfnamefont {J.~P.}\ \bibnamefont {Dodson}}, \bibinfo {author}
  {\bibfnamefont {E.~R.}\ \bibnamefont {MacQuarrie}}, \bibinfo {author}
  {\bibfnamefont {D.~E.}\ \bibnamefont {Savage}}, \bibinfo {author}
  {\bibfnamefont {M.~G.}\ \bibnamefont {Lagally}}, \bibinfo {author}
  {\bibfnamefont {S.~N.}\ \bibnamefont {Coppersmith}}, \bibinfo {author}
  {\bibfnamefont {M.~A.}\ \bibnamefont {Eriksson}},\ and\ \bibinfo {author}
  {\bibfnamefont {J.~M.}\ \bibnamefont {Taylor}},\ }\bibfield  {title}
  {\bibinfo {title} {Autotuning of double-dot devices in situ with machine
  learning},\ }\href {https://doi.org/10.1103/PhysRevApplied.13.034075}
  {\bibfield  {journal} {\bibinfo  {journal} {Phys. Rev. Applied}\ }\textbf
  {\bibinfo {volume} {13}},\ \bibinfo {pages} {034075} (\bibinfo {year}
  {2020})}\BibitemShut {NoStop}%
\bibitem [{\citenamefont {Moon}\ \emph {et~al.}(2020)\citenamefont {Moon},
  \citenamefont {Lennon}, \citenamefont {Kirkpatrick}, \citenamefont {van
  Esbroeck}, \citenamefont {Camenzind}, \citenamefont {Yu}, \citenamefont
  {Vigneau}, \citenamefont {Zumb\"uhl}, \citenamefont {Briggs}, \citenamefont
  {Osborne}, \citenamefont {Sejdinovic}, \citenamefont {Laird},\ and\
  \citenamefont {Ares}}]{moon2020machine}%
  \BibitemOpen
  \bibfield  {author} {\bibinfo {author} {\bibfnamefont {H.}~\bibnamefont
  {Moon}}, \bibinfo {author} {\bibfnamefont {D.~T.}\ \bibnamefont {Lennon}},
  \bibinfo {author} {\bibfnamefont {J.}~\bibnamefont {Kirkpatrick}}, \bibinfo
  {author} {\bibfnamefont {N.~M.}\ \bibnamefont {van Esbroeck}}, \bibinfo
  {author} {\bibfnamefont {L.~C.}\ \bibnamefont {Camenzind}}, \bibinfo {author}
  {\bibfnamefont {L.}~\bibnamefont {Yu}}, \bibinfo {author} {\bibfnamefont
  {F.}~\bibnamefont {Vigneau}}, \bibinfo {author} {\bibfnamefont {D.~M.}\
  \bibnamefont {Zumb\"uhl}}, \bibinfo {author} {\bibfnamefont {G.~A.~D.}\
  \bibnamefont {Briggs}}, \bibinfo {author} {\bibfnamefont {M.~A.}\
  \bibnamefont {Osborne}}, \bibinfo {author} {\bibfnamefont {D.}~\bibnamefont
  {Sejdinovic}}, \bibinfo {author} {\bibfnamefont {E.~A.}\ \bibnamefont
  {Laird}},\ and\ \bibinfo {author} {\bibfnamefont {N.}~\bibnamefont {Ares}},\
  }\bibfield  {title} {\bibinfo {title} {Machine learning enables completely
  automatic tuning of a quantum device faster than human experts},\ }\href
  {https://www.nature.com/articles/s41467-020-17835-9} {\bibfield  {journal}
  {\bibinfo  {journal} {Nat. Commun.}\ }\textbf {\bibinfo {volume} {11}},\
  \bibinfo {pages} {4161} (\bibinfo {year} {2020})}\BibitemShut {NoStop}%
\bibitem [{\citenamefont {Schuff}\ \emph {et~al.}(2026)\citenamefont {Schuff},
  \citenamefont {Carballido}, \citenamefont {Kotzagiannidis}, \citenamefont
  {Calvo}, \citenamefont {Caselli}, \citenamefont {Rawling}, \citenamefont
  {Craig}, \citenamefont {van Straaten}, \citenamefont {Severin}, \citenamefont
  {Fedele}, \citenamefont {Svab}, \citenamefont {Chevalier~Kwon}, \citenamefont
  {Eggli}, \citenamefont {Patlatiuk}, \citenamefont {Korda}, \citenamefont
  {Zumbühl},\ and\ \citenamefont {Ares}}]{schuff2024fully}%
  \BibitemOpen
  \bibfield  {author} {\bibinfo {author} {\bibfnamefont {J.}~\bibnamefont
  {Schuff}}, \bibinfo {author} {\bibfnamefont {M.~J.}\ \bibnamefont
  {Carballido}}, \bibinfo {author} {\bibfnamefont {M.}~\bibnamefont
  {Kotzagiannidis}}, \bibinfo {author} {\bibfnamefont {J.~C.}\ \bibnamefont
  {Calvo}}, \bibinfo {author} {\bibfnamefont {M.}~\bibnamefont {Caselli}},
  \bibinfo {author} {\bibfnamefont {J.}~\bibnamefont {Rawling}}, \bibinfo
  {author} {\bibfnamefont {D.~L.}\ \bibnamefont {Craig}}, \bibinfo {author}
  {\bibfnamefont {B.}~\bibnamefont {van Straaten}}, \bibinfo {author}
  {\bibfnamefont {B.}~\bibnamefont {Severin}}, \bibinfo {author} {\bibfnamefont
  {F.}~\bibnamefont {Fedele}}, \bibinfo {author} {\bibfnamefont
  {S.}~\bibnamefont {Svab}}, \bibinfo {author} {\bibfnamefont {P.}~\bibnamefont
  {Chevalier~Kwon}}, \bibinfo {author} {\bibfnamefont {R.~S.}\ \bibnamefont
  {Eggli}}, \bibinfo {author} {\bibfnamefont {T.}~\bibnamefont {Patlatiuk}},
  \bibinfo {author} {\bibfnamefont {N.}~\bibnamefont {Korda}}, \bibinfo
  {author} {\bibfnamefont {D.~M.}\ \bibnamefont {Zumbühl}},\ and\ \bibinfo
  {author} {\bibfnamefont {N.}~\bibnamefont {Ares}},\ }\bibfield  {title}
  {\bibinfo {title} {Fully autonomous tuning of a spin qubit},\ }\href
  {http://dx.doi.org/10.1038/s41928-025-01562-4} {\bibfield  {journal}
  {\bibinfo  {journal} {Nat. Electron.}\ }\textbf {\bibinfo {volume} {9}},\
  \bibinfo {pages} {304} (\bibinfo {year} {2026})}\BibitemShut {NoStop}%
\bibitem [{\citenamefont {Carlsson}\ \emph {et~al.}(2026)\citenamefont
  {Carlsson}, \citenamefont {Poggiali}, \citenamefont {Elsayed}, \citenamefont
  {van Straaten}, \citenamefont {Crielaard}, \citenamefont {Stehouwer},
  \citenamefont {Veldhorst}, \citenamefont {Scappucci},\ and\ \citenamefont
  {Ares}}]{carlsson2026fullyautonomoustuningmodular}%
  \BibitemOpen
  \bibfield  {author} {\bibinfo {author} {\bibfnamefont {C.}~\bibnamefont
  {Carlsson}}, \bibinfo {author} {\bibfnamefont {F.}~\bibnamefont {Poggiali}},
  \bibinfo {author} {\bibfnamefont {A.}~\bibnamefont {Elsayed}}, \bibinfo
  {author} {\bibfnamefont {B.}~\bibnamefont {van Straaten}}, \bibinfo {author}
  {\bibfnamefont {D.}~\bibnamefont {Crielaard}}, \bibinfo {author}
  {\bibfnamefont {L.~E.~A.}\ \bibnamefont {Stehouwer}}, \bibinfo {author}
  {\bibfnamefont {M.}~\bibnamefont {Veldhorst}}, \bibinfo {author}
  {\bibfnamefont {G.}~\bibnamefont {Scappucci}},\ and\ \bibinfo {author}
  {\bibfnamefont {N.}~\bibnamefont {Ares}},\ }\bibfield  {title} {\bibinfo
  {title} {Fully autonomous tuning of a modular spin qubit tile},\ }\href
  {https://arxiv.org/abs/2612.18874} {\bibfield  {journal} {\bibinfo  {journal}
  {arXiv preprint arXiv:2612.18874}\ } (\bibinfo {year} {2026})}\BibitemShut
  {NoStop}%
\bibitem [{\citenamefont {Krause}\ \emph {et~al.}(2022)\citenamefont {Krause},
  \citenamefont {Chatterjee}, \citenamefont {Kuemmeth},\ and\ \citenamefont
  {van Nieuwenburg}}]{krause2022coulomb}%
  \BibitemOpen
  \bibfield  {author} {\bibinfo {author} {\bibfnamefont {O.}~\bibnamefont
  {Krause}}, \bibinfo {author} {\bibfnamefont {A.}~\bibnamefont {Chatterjee}},
  \bibinfo {author} {\bibfnamefont {F.}~\bibnamefont {Kuemmeth}},\ and\
  \bibinfo {author} {\bibfnamefont {E.~P.~L.}\ \bibnamefont {van
  Nieuwenburg}},\ }\bibfield  {title} {\bibinfo {title} {Learning {Coulomb}
  diamonds in large quantum dot arrays},\ }\href
  {https://doi.org/10.21468/SciPostPhys.13.4.084} {\bibfield  {journal}
  {\bibinfo  {journal} {SciPost Phys.}\ }\textbf {\bibinfo {volume} {13}},\
  \bibinfo {pages} {084} (\bibinfo {year} {2022})}\BibitemShut {NoStop}%
\bibitem [{\citenamefont {Chatterjee}\ \emph {et~al.}(2022)\citenamefont
  {Chatterjee}, \citenamefont {Ansaloni}, \citenamefont {Rasmussen},
  \citenamefont {Brovang}, \citenamefont {Fedele}, \citenamefont
  {Bohuslavskyi}, \citenamefont {Krause},\ and\ \citenamefont
  {Kuemmeth}}]{chatterjee2022autonomous}%
  \BibitemOpen
  \bibfield  {author} {\bibinfo {author} {\bibfnamefont {A.}~\bibnamefont
  {Chatterjee}}, \bibinfo {author} {\bibfnamefont {F.}~\bibnamefont
  {Ansaloni}}, \bibinfo {author} {\bibfnamefont {T.}~\bibnamefont {Rasmussen}},
  \bibinfo {author} {\bibfnamefont {B.}~\bibnamefont {Brovang}}, \bibinfo
  {author} {\bibfnamefont {F.}~\bibnamefont {Fedele}}, \bibinfo {author}
  {\bibfnamefont {H.}~\bibnamefont {Bohuslavskyi}}, \bibinfo {author}
  {\bibfnamefont {O.}~\bibnamefont {Krause}},\ and\ \bibinfo {author}
  {\bibfnamefont {F.}~\bibnamefont {Kuemmeth}},\ }\bibfield  {title} {\bibinfo
  {title} {Autonomous estimation of high-dimensional {Coulomb} diamonds from
  sparse measurements},\ }\href
  {https://doi.org/10.1103/PhysRevApplied.18.064040} {\bibfield  {journal}
  {\bibinfo  {journal} {Phys. Rev. Applied}\ }\textbf {\bibinfo {volume}
  {18}},\ \bibinfo {pages} {064040} (\bibinfo {year} {2022})}\BibitemShut
  {NoStop}%
\bibitem [{\citenamefont {Hader}\ \emph {et~al.}(2025)\citenamefont {Hader},
  \citenamefont {Fuchs}, \citenamefont {Fleitmann}, \citenamefont {Havemann},
  \citenamefont {Scherer}, \citenamefont {Vogelbruch}, \citenamefont {Geck},\
  and\ \citenamefont {van Waasen}}]{hader2025automated}%
  \BibitemOpen
  \bibfield  {author} {\bibinfo {author} {\bibfnamefont {F.}~\bibnamefont
  {Hader}}, \bibinfo {author} {\bibfnamefont {F.}~\bibnamefont {Fuchs}},
  \bibinfo {author} {\bibfnamefont {S.}~\bibnamefont {Fleitmann}}, \bibinfo
  {author} {\bibfnamefont {K.}~\bibnamefont {Havemann}}, \bibinfo {author}
  {\bibfnamefont {B.}~\bibnamefont {Scherer}}, \bibinfo {author} {\bibfnamefont
  {J.}~\bibnamefont {Vogelbruch}}, \bibinfo {author} {\bibfnamefont
  {L.}~\bibnamefont {Geck}},\ and\ \bibinfo {author} {\bibfnamefont
  {S.}~\bibnamefont {van Waasen}},\ }\bibfield  {title} {\bibinfo {title}
  {Automated charge transition detection in quantum dot charge stability
  diagrams},\ }\href {https://doi.org/10.1109/TQE.2025.3596392} {\bibfield
  {journal} {\bibinfo  {journal} {IEEE Transactions on Quantum Engineering}\
  }\textbf {\bibinfo {volume} {6}},\ \bibinfo {pages} {1} (\bibinfo {year}
  {2025})}\BibitemShut {NoStop}%
\bibitem [{\citenamefont {Marchand}\ \emph {et~al.}(2025)\citenamefont
  {Marchand}, \citenamefont {Schorling}, \citenamefont {Carlsson},
  \citenamefont {Schuff}, \citenamefont {van Straaten}, \citenamefont {Patti},
  \citenamefont {Fedele}, \citenamefont {Ziegler}, \citenamefont {Girdhar},
  \citenamefont {Vaidhyanathan},\ and\ \citenamefont {Ares}}]{marchand2025end}%
  \BibitemOpen
  \bibfield  {author} {\bibinfo {author} {\bibfnamefont {R.}~\bibnamefont
  {Marchand}}, \bibinfo {author} {\bibfnamefont {L.}~\bibnamefont {Schorling}},
  \bibinfo {author} {\bibfnamefont {C.}~\bibnamefont {Carlsson}}, \bibinfo
  {author} {\bibfnamefont {J.}~\bibnamefont {Schuff}}, \bibinfo {author}
  {\bibfnamefont {B.}~\bibnamefont {van Straaten}}, \bibinfo {author}
  {\bibfnamefont {T.~L.}\ \bibnamefont {Patti}}, \bibinfo {author}
  {\bibfnamefont {F.}~\bibnamefont {Fedele}}, \bibinfo {author} {\bibfnamefont
  {J.}~\bibnamefont {Ziegler}}, \bibinfo {author} {\bibfnamefont
  {P.}~\bibnamefont {Girdhar}}, \bibinfo {author} {\bibfnamefont
  {P.}~\bibnamefont {Vaidhyanathan}},\ and\ \bibinfo {author} {\bibfnamefont
  {N.}~\bibnamefont {Ares}},\ }\bibfield  {title} {\bibinfo {title} {End-to-end
  analysis of charge stability diagrams with transformers},\ }\href
  {10.48550/arXiv.2508.15710} {\bibfield  {journal} {\bibinfo  {journal} {arXiv
  preprint arXiv:2508.15710}\ } (\bibinfo {year} {2025})}\BibitemShut {NoStop}%
\bibitem [{\citenamefont {Weber}\ and\ \citenamefont
  {Zwolak}(2026)}]{weber2026gannet}%
  \BibitemOpen
  \bibfield  {author} {\bibinfo {author} {\bibfnamefont {B.}~\bibnamefont
  {Weber}}\ and\ \bibinfo {author} {\bibfnamefont {J.~P.}\ \bibnamefont
  {Zwolak}},\ }\bibfield  {title} {\bibinfo {title} {{GAnnET}: A principled
  approach to automatically annotating charge stability diagrams},\ }\href
  {https://doi.org/10.1016/j.newton.2026.100600} {\bibfield  {journal}
  {\bibinfo  {journal} {Newton}\ }\textbf {\bibinfo {volume} {2}},\ \bibinfo
  {pages} {100600} (\bibinfo {year} {2026})}\BibitemShut {NoStop}%
\bibitem [{\citenamefont {Rao}\ \emph {et~al.}(2025)\citenamefont {Rao},
  \citenamefont {Buterakos}, \citenamefont {van Straaten}, \citenamefont
  {John}, \citenamefont {Yu}, \citenamefont {Oosterhout}, \citenamefont
  {Stehouwer}, \citenamefont {Scappucci}, \citenamefont {Veldhorst},
  \citenamefont {Borsoi},\ and\ \citenamefont {Zwolak}}]{rao2025modular}%
  \BibitemOpen
  \bibfield  {author} {\bibinfo {author} {\bibfnamefont {A.~S.}\ \bibnamefont
  {Rao}}, \bibinfo {author} {\bibfnamefont {D.}~\bibnamefont {Buterakos}},
  \bibinfo {author} {\bibfnamefont {B.}~\bibnamefont {van Straaten}}, \bibinfo
  {author} {\bibfnamefont {V.}~\bibnamefont {John}}, \bibinfo {author}
  {\bibfnamefont {C.~X.}\ \bibnamefont {Yu}}, \bibinfo {author} {\bibfnamefont
  {S.~D.}\ \bibnamefont {Oosterhout}}, \bibinfo {author} {\bibfnamefont
  {L.}~\bibnamefont {Stehouwer}}, \bibinfo {author} {\bibfnamefont
  {G.}~\bibnamefont {Scappucci}}, \bibinfo {author} {\bibfnamefont
  {M.}~\bibnamefont {Veldhorst}}, \bibinfo {author} {\bibfnamefont
  {F.}~\bibnamefont {Borsoi}},\ and\ \bibinfo {author} {\bibfnamefont {J.~P.}\
  \bibnamefont {Zwolak}},\ }\bibfield  {title} {\bibinfo {title} {Modular
  autonomous virtualization system for two-dimensional semiconductor quantum
  dot arrays},\ }\href {https://link.aps.org/doi/10.1103/PhysRevX.15.021034}
  {\bibfield  {journal} {\bibinfo  {journal} {Phys. Rev. X}\ }\textbf {\bibinfo
  {volume} {15}},\ \bibinfo {pages} {021034} (\bibinfo {year}
  {2025})}\BibitemShut {NoStop}%
\bibitem [{\citenamefont {Wang}\ \emph {et~al.}(2024)\citenamefont {Wang},
  \citenamefont {Rooney},\ and\ \citenamefont {Jiang}}]{wang2024efficient}%
  \BibitemOpen
  \bibfield  {author} {\bibinfo {author} {\bibfnamefont {W.}~\bibnamefont
  {Wang}}, \bibinfo {author} {\bibfnamefont {J.~D.}\ \bibnamefont {Rooney}},\
  and\ \bibinfo {author} {\bibfnamefont {H.}~\bibnamefont {Jiang}},\ }\bibfield
   {title} {\bibinfo {title} {Efficient characterization of a double quantum
  dot using the {Hubbard} model},\ }\href {https://doi.org/10.1063/5.0215622}
  {\bibfield  {journal} {\bibinfo  {journal} {J. Appl. Phys.}\ }\textbf
  {\bibinfo {volume} {136}},\ \bibinfo {pages} {044401} (\bibinfo {year}
  {2024})}\BibitemShut {NoStop}%
\bibitem [{\citenamefont {Losert}\ \emph {et~al.}(2026)\citenamefont {Losert},
  \citenamefont {Denora}, \citenamefont {van Straaten}, \citenamefont
  {Oosterhout}, \citenamefont {Stehouwer}, \citenamefont {Scappucci},
  \citenamefont {Veldhorst},\ and\ \citenamefont
  {Zwolak}}]{losert2026automated}%
  \BibitemOpen
  \bibfield  {author} {\bibinfo {author} {\bibfnamefont {M.~P.~R.}\
  \bibnamefont {Losert}}, \bibinfo {author} {\bibfnamefont {D.}~\bibnamefont
  {Denora}}, \bibinfo {author} {\bibfnamefont {B.}~\bibnamefont {van
  Straaten}}, \bibinfo {author} {\bibfnamefont {S.~D.}\ \bibnamefont
  {Oosterhout}}, \bibinfo {author} {\bibfnamefont {L.}~\bibnamefont
  {Stehouwer}}, \bibinfo {author} {\bibfnamefont {G.}~\bibnamefont
  {Scappucci}}, \bibinfo {author} {\bibfnamefont {M.}~\bibnamefont
  {Veldhorst}},\ and\ \bibinfo {author} {\bibfnamefont {J.~P.}\ \bibnamefont
  {Zwolak}},\ }\bibfield  {title} {\bibinfo {title} {Automated electrostatic
  characterization of quantum dot devices in single- and bilayer
  heterostructures},\ }\href
  {https://www.nature.com/articles/s41535-026-00921-4} {\bibfield  {journal}
  {\bibinfo  {journal} {npj Quantum Mater.}\ } (\bibinfo {year}
  {2026})}\BibitemShut {NoStop}%
\bibitem [{\citenamefont {Taylor}\ and\ \citenamefont
  {Das~Sarma}(2025)}]{taylor2025neural}%
  \BibitemOpen
  \bibfield  {author} {\bibinfo {author} {\bibfnamefont {J.~R.}\ \bibnamefont
  {Taylor}}\ and\ \bibinfo {author} {\bibfnamefont {S.}~\bibnamefont
  {Das~Sarma}},\ }\bibfield  {title} {\bibinfo {title} {Neural network based
  deep learning analysis of semiconductor quantum dot qubits for automated
  control},\ }\href {https://link.aps.org/doi/10.1103/PhysRevB.111.035301}
  {\bibfield  {journal} {\bibinfo  {journal} {Phys. Rev. B}\ }\textbf {\bibinfo
  {volume} {111}},\ \bibinfo {pages} {035301} (\bibinfo {year}
  {2025})}\BibitemShut {NoStop}%
\bibitem [{\citenamefont {Taylor}\ \emph {et~al.}(2026)\citenamefont {Taylor},
  \citenamefont {Laubscher},\ and\ \citenamefont
  {Das~Sarma}}]{taylor2026predicting}%
  \BibitemOpen
  \bibfield  {author} {\bibinfo {author} {\bibfnamefont {J.~R.}\ \bibnamefont
  {Taylor}}, \bibinfo {author} {\bibfnamefont {K.}~\bibnamefont {Laubscher}},\
  and\ \bibinfo {author} {\bibfnamefont {S.}~\bibnamefont {Das~Sarma}},\
  }\bibfield  {title} {\bibinfo {title} {Predicting spin-orbit coupling in hole
  spin qubit arrays with vision-transformer-based neural networks on a
  generalized {Hubbard} model},\ }\href
  {https://link.aps.org/doi/10.1103/tzgq-ndgn} {\bibfield  {journal} {\bibinfo
  {journal} {Phys. Rev. B}\ }\textbf {\bibinfo {volume} {114}},\ \bibinfo
  {pages} {334110} (\bibinfo {year} {2026})}\BibitemShut {NoStop}%
\bibitem [{\citenamefont {Taylor}\ and\ \citenamefont
  {Das~Sarma}(2026)}]{taylor2026large}%
  \BibitemOpen
  \bibfield  {author} {\bibinfo {author} {\bibfnamefont {J.~R.}\ \bibnamefont
  {Taylor}}\ and\ \bibinfo {author} {\bibfnamefont {S.}~\bibnamefont
  {Das~Sarma}},\ }\bibfield  {title} {\bibinfo {title} {Large scale
  optimization of disordered {Hubbard} models through tensor and neural
  networks},\ }\href {https://arxiv.org/abs/2604.18711} {\bibfield  {journal}
  {\bibinfo  {journal} {arXiv preprint arXiv:2604.18711}\ } (\bibinfo {year}
  {2026})}\BibitemShut {NoStop}%
\bibitem [{\citenamefont {Kreft}\ \emph {et~al.}(2026)\citenamefont {Kreft},
  \citenamefont {van Nieuwenburg},\ and\ \citenamefont
  {Krzywda}}]{kreft2026learningquantumdotarrays}%
  \BibitemOpen
  \bibfield  {author} {\bibinfo {author} {\bibfnamefont {B.}~\bibnamefont
  {Kreft}}, \bibinfo {author} {\bibfnamefont {E.}~\bibnamefont {van
  Nieuwenburg}},\ and\ \bibinfo {author} {\bibfnamefont {J.~A.}\ \bibnamefont
  {Krzywda}},\ }\bibfield  {title} {\bibinfo {title} {Learning quantum dot
  arrays from sets of charge stability diagrams},\ }\href
  {https://arxiv.org/abs/2612.26880} {\bibfield  {journal} {\bibinfo  {journal}
  {arXiv preprint arXiv:2612.26880}\ } (\bibinfo {year} {2026})}\BibitemShut
  {NoStop}%
\bibitem [{\citenamefont {Buterakos}\ \emph {et~al.}(2026)\citenamefont
  {Buterakos}, \citenamefont {Kalantre}, \citenamefont {Ziegler}, \citenamefont
  {Taylor},\ and\ \citenamefont {Zwolak}}]{buterakos2026qdflow}%
  \BibitemOpen
  \bibfield  {author} {\bibinfo {author} {\bibfnamefont {D.~L.}\ \bibnamefont
  {Buterakos}}, \bibinfo {author} {\bibfnamefont {S.~S.}\ \bibnamefont
  {Kalantre}}, \bibinfo {author} {\bibfnamefont {J.}~\bibnamefont {Ziegler}},
  \bibinfo {author} {\bibfnamefont {J.~M.}\ \bibnamefont {Taylor}},\ and\
  \bibinfo {author} {\bibfnamefont {J.~P.}\ \bibnamefont {Zwolak}},\ }\bibfield
   {title} {\bibinfo {title} {{QDFlow: A Python} package for physics
  simulations of quantum dot devices},\ }\href
  {http://dx.doi.org/10.21468/SciPostPhysCodeb.65} {\bibfield  {journal}
  {\bibinfo  {journal} {SciPost Physics Codebases}\ }\textbf {\bibinfo {volume}
  {65}} (\bibinfo {year} {2026})}\BibitemShut {NoStop}%
\end{thebibliography}%
\clearpage

\appendix
\section{Details of the QDFlow simulations}
\label{app:physical-model}
\setcounter{figure}{0}
\setcounter{table}{0}
\renewcommand{\thefigure}{\Alph{section}\arabic{figure}}
\renewcommand{\thetable}{\Alph{section}\arabic{table}}
\renewcommand{\theHfigure}{appendix.\Alph{section}.\arabic{figure}}
\renewcommand{\theHtable}{appendix.\Alph{section}.\arabic{table}}
We consider a linear device with four gate-defined quantum dots and four nearby charge sensors, as illustrated in Fig.~\ref{fig:device-schematic}{}. Alternating plunger and barrier gates define the confinement along a nanowire connected to left and right reservoirs. Each sensor is located near a dot but also responds to charge on neighboring dots.

We use QDFlow's semiclassical model of a one-dimensional nanowire connected to reservoirs and controlled by transverse cylindrical gates~\cite{buterakos2026qdflow}. Plunger gates primarily control confinement, while barrier gates control the separation between wells and their isolation from the reservoirs. QDFlow parameterizes each gate voltage by the potential it would produce directly beneath the gate along the nanowire in the absence of the other gates, with the gate lever arm absorbed into this quantity. We denote these input values for plunger $i$ and barrier $j$ by $\widetilde V_{p_i}$ and $V_{b_j}$, respectively. These are the absolute gate settings used by the model; below, we express the plunger-voltage scans relative to a device-dependent reference setting.

The presence of neighboring gates redistributes the surface charge on each gate, thereby modifying the electrostatic potential it produces along the nanowire. QDFlow approximates this redistribution by assuming that the induced charge on each cylindrical gate is rotationally symmetric about its axis. Within this approximation, the induced charges rescale the amplitude $V_i'$ of the screened potential profile associated with each gate. Collecting the specified gate inputs into $\boldsymbol V_g=(V_{g_1},\ldots,V_{g_{N_g}})^T$, where $N_g$ is the total number of gates, the potential along the nanowire is constructed as
\begin{equation}
\begin{aligned}
 F_i(x,z)&=\frac{\mathcal K_0\!\left(\sqrt{(x-x_i)^2+(z+h_i)^2}/\lambda_i\right)}
 {\mathcal K_0(h_i/\lambda_i)},\\
 G_{ij}&=\begin{cases}
 1,&i=j,\\
 F_j(x_i,-h_i)/F_j(x_j,\rho_j-h_j),&i\ne j,
 \end{cases}\\
 V_i&=\sum_jG_{ij}V_j',\qquad
 \boldsymbol{V}'_g=\mathbf G^{-1}\boldsymbol{V}_g,\\
 \Phi(x)&=\sum_iV_i'F_i(x,0)
 =\sum_{i,j}F_i(x,0)(G^{-1})_{ij}V_j.
\end{aligned}
\label{eq:main-gates}
\end{equation}
Here $x$ is the coordinate along the nanowire, which lies at $z=0$, while gate $i$ is centered at $(x_i,-h_i)$ at a distance $h_i$ from the nanowire. The gate radius and screening length are denoted by $\rho_i$ and $\lambda_i$, respectively, and $\mathcal K_0$ is the modified Bessel function of the second kind of order zero. The profile $F_i(x,z)$ describes the potential of an isolated gate with unit amplitude, normalized such that $F_i(x_i,0)=1$. The matrix $\mathbf G$ accounts for the electrostatic influence of neighboring gates, relating the specified input amplitudes $V_i$ to the corrected amplitudes $V_i'$. Its inverse therefore determines the effective amplitudes after including the induced-charge corrections. The total gate potential $\Phi(x)$ along the nanowire is obtained by summing the corresponding screened profiles.

At each gate configuration, QDFlow then self-consistently determines the electron density $n(x)$ from
\begin{align}
 n(x)&=\frac{g_0}{\beta}\ln\!\left[1+e^{\beta[\mu-\epsilon_{\rm TF}(x)]}\right],
 \label{eq:main-density}\\
 \epsilon_{\rm TF}(x)&=q\Phi(x)+\int K(x,x')n(x')\,dx',
 \label{eq:main-potential}
\end{align}
where $K(x,x')=K_0/\sqrt{(x-x')^2+\sigma^2}$ describes the Coulomb interaction. Here $g_0$ is the density-of-states parameter, $\mu$ is the reservoir chemical potential, and $\beta$ is the inverse-temperature parameter, while $q=-1$ for electrons in QDFlow's units. The parameters $K_0$ and $\sigma$ determine the interaction strength and short-distance regularization, respectively.

From the resulting density profile, QDFlow identifies the individual charge islands. To this end, consecutive spatial grid points satisfying $n(x)>\gamma\max_x n(x)$ are grouped into candidate islands, where $\gamma$ is a dimensionless density cutoff. Candidates with integrated density below $Z_{\min}$ are removed, as are regions connected to the simulation endpoints. The remaining intervals $I_i$ define the confined charge islands. When the density between neighboring dots remains above the cutoff, they are treated as a single merged island. The positions, sizes, and number of islands therefore depend on the calculated density profile. For each island, QDFlow determines the continuous induced charge $Z_i$ and density-weighted center $\bar{x}_i$ according to
\begin{equation}
 Z_i=\int_{I_i}n(x)\,dx,\qquad
 \bar{x}_i=\frac{1}{Z_i}\int_{I_i}x n(x)\,dx.
 \label{eq:main-island-properties}
\end{equation}

QDFlow then constructs a symmetric charging-energy matrix $\mathbf{E}$, with one row and column for each resolved island. Its elements are given by
\begin{align}
 E_{ij}&=\frac{1}{Z_iZ_j+\eta_C}\Bigg[
 c_k\delta_{ij}\int_{I_i}n(x)^2\,dx\nonumber\\
 &\quad+\frac12\int_{I_i}\!dx\int_{I_j}\!dx'\,
 n(x)K(x,x')n(x')\Bigg].
 \label{eq:main-energy-matrix}
\end{align}
Here $c_k$ sets the kinetic-energy contribution, $\delta_{ij}$ is the Kronecker delta, and $\eta_C$ is a small numerical regularizer. The double integral accounts for Coulomb interactions within an island ($i=j$) or between different islands ($i\ne j$), while the kinetic term contributes only to the diagonal elements. Each $E_{ij}$ has units of energy. Importantly, the charging-energy matrix is recalculated from the charge density at each gate configuration rather than being held fixed as in a constant-capacitance model.

Finally, QDFlow determines the stable integer charge occupations by minimizing the total charging energy
\begin{equation}
 E_{\rm ch}(\boldsymbol{Q})=(\boldsymbol{Q}-\boldsymbol{Z})^T
 \mathbf{E}(\boldsymbol{Q}-\boldsymbol{Z}).
 \label{eq:appendix-capacitance}
\end{equation}
Here $\boldsymbol Q$ contains the nonnegative integer occupations $Q_i$ of the resolved islands, while the Thomas--Fermi charges $Z_i$ are generally noninteger. QDFlow evaluates the charging energy for nearby integer configurations and selects the one with the lowest energy. By default, the search considers $Q_i=\lfloor Z_i\rfloor$ and $\lfloor Z_i\rfloor+1$ for each island. Because the off-diagonal elements of $\mathbf E$ couple the occupations of different islands, the minimum-energy configuration cannot generally be determined by rounding each $Z_i$ independently. Charge transitions occur when a different integer configuration becomes energetically favorable. The resulting island occupations are mapped onto the nominal dot channels. At a given reference-relative plunger setting $\boldsymbol V_p$, we denote the discrete occupation assigned to nominal dot channel $c$ by $Q_c(\boldsymbol V_p)$; the complete set of these channel occupations forms the clean occupation label $Q(\boldsymbol V_p)$. Here, we leave the dependence on the barrier voltages and other device-specific parameters implicit, since these are held fixed during the plunger-voltage scans considered in the main text.

\subsection{Sensor Model}

QDFlow models the charge-sensor response by distributing the integer occupation $Q_i$ of each island $I_i$ in proportion to its Thomas--Fermi density, giving an electron-number density $Q_i n(x)/Z_i$. For a sensor at position $(x_s,y_s,z_s)$, we define
\begin{align}
 d_s&=\sqrt{y_s^2+z_s^2},\nonumber\\
 r_s(x)&=\sqrt{(x-x_s)^2+d_s^2},\nonumber\\
 k_s(x)&=\frac{d_s}{r_s(x)}
 \exp\!\left[-\frac{r_s(x)-d_s}{\lambda_s}\right],
 \label{eq:main-sensor-kernel}
\end{align}
where $d_s$ is the shortest distance from the sensor to the wire, $r_s(x)$ is its distance from position $x$ on the wire, and $\lambda_s$ is the screening length. The kernel is normalized such that $k_s(x_s)=1$. The clean sensor response is then given by
\begin{equation}
 S_s=q\sum_i Q_iw_{si},\qquad
 w_{si}=\frac{1}{Z_i}\int_{I_i}k_s(x)n(x)\,dx,
 \label{eq:main-sensor}
\end{equation}
where $w_{si}$ describes the contribution of a single charge distributed over island $i$ to sensor $s$, and $q$ sets the carrier sign. The response is thus a normalized Coulomb potential, with contributions from all charge islands. Consequently, each sensor responds to multiple dots even in the absence of measurement noise. At a given absolute plunger setting $\widetilde{\boldsymbol V}_p$, we collect the clean responses of the four charge sensors into the vector $S(\widetilde{\boldsymbol V}_p)$.

The gate centers are equally spaced, with no placement errors, whereas the positions and sizes of the charge islands emerge self-consistently from the electrostatic potential. The four charge sensors have a nominal center-to-center spacing of $200~\text{nm}$ along the nanowire and are offset laterally by $250~\text{nm}$ from the channel axis ($y=-250~\text{nm}$). For each device realization, we independently sample spatial placement errors $\delta x_s,\delta y_s\sim\mathcal N(0,(30~\text{nm})^2)$ for each sensor, while keeping $z_s=0$ fixed.

\subsection{Noise and Measurement Augmentation}

We augment each clean two-dimensional sensor-potential map independently with separate noise realizations for each sensor. White noise introduces independent Gaussian fluctuations at each voltage point, while pink noise produces spatially correlated fluctuations across both scan axes. Random telegraph noise adds piecewise-constant offsets along the first scan axis, with alternating signs, randomly varying magnitudes, and dwell lengths drawn from geometric distributions. Latching is modeled by shifting individual scan lines along the same axis by a geometrically distributed number of pixels, with the displacement direction selected independently for each map. Unintended-dot transitions are represented by a family of parallel, smoothly broadened charge steps with random orientation, while convolution with a normalized $\operatorname{sech}^2$ kernel broadens transitions along the first scan axis.

These effects are applied sequentially, beginning with latching and unintended-dot transitions, followed by transition broadening and additive white, pink, and random-telegraph noise. For a clean sensor map $S$, the resulting noisy map is given by
\begin{equation}
 \widetilde S
 =\mathcal B_{\xi_{\rm br}}\!\left[
   \mathcal L_{\xi_{\rm lat}}[S]+D_{\xi_{\rm ud}}
  \right]
 +\eta_{\rm white}+\eta_{\rm pink}+\eta_{\rm RTN}
 \equiv \mathcal A_{\boldsymbol\xi}[S],
 \label{eq:measurement-augmentation}
\end{equation}
where $\mathcal L$ describes the latching displacement, $D$ the unintended-dot contribution, and $\mathcal B$ the transition broadening. The three $\eta$ terms represent additive white, pink, and random-telegraph noise, respectively, while $\boldsymbol\xi$ collects the sampled augmentation parameters. Thus, $\widetilde S$ includes both measurement noise and distortions of the underlying sensor response. The parameter distributions used for the different noise mechanisms, together with the physical simulation parameters, are summarized in Table~\ref{tab:qdflow-defaults}.

To test the effect of unknown sensor gains and offsets, we replace $\widetilde S$ by $g\widetilde S+b$, drawing $g\sim\mathcal U(0.7,1.3)$ and $b\sim\mathcal U(-25,25)$ independently for each sensor map. For a network trained on unnormalized maps, the per-site fidelity falls from $97.94\%$ to $37.73\%$. With normalized maps, the fidelity remains $97.56\%$.

\subsection{Effective Hubbard parameters when dots merge or disappear}
\label{sec:four-dot-continuation}

When QDFlow resolves four separate charge islands, we obtain $\epsilon_i$, $U_i$, and $V_{ij}$ directly from the charging-energy matrix $\mathbf E$ and the induced charges $\boldsymbol Z$ at the requested voltages. When fewer than four islands are resolved, these parameters are no longer directly available for all nominal sites. To assign a fixed four-site description, we consider nearby gate configurations in which the islands are separately resolved. If a dot disappears, we increase the plunger voltages on the empty sites by a common offset $\delta$, keeping the other gates fixed. If the occupations do not identify an empty site, we shift all four plungers together. For merged dots, we instead make the barrier voltages between the merged neighbors more negative until their islands separate. If a site is still empty at a shifted barrier setting, we apply the plunger procedure there.

For each adjustment, we locate the threshold offset $\delta_*$ at which four separate islands appear using bracketing and bisection. On the resolved side of this threshold, we evaluate the charging parameters at $\delta/\delta_* = 1.2,\,1.5,\,2.0,\,2.5$. Using at least two successful evaluations, we fit each $\epsilon_i(\delta)$ to a straight line and extrapolate to the original gate setting ($\delta=0$). For $U_i$ and $V_{ij}$ we retain the full interaction matrix from the successful evaluation closest to the threshold. In the tuning simulations of Figs.~\ref{fig:paper-flow-one-step} and~\ref{fig:paper-flow-results}, we instead average $U_i$ and $V_{ij}$ over the successful plunger offsets for a missing dot. For merged dots, we always use the closest successful barrier setting. The corresponding sampling offset approaches zero as the original gate setting approaches the boundary between resolved and merged or missing islands. With these interactions fixed, we adjust the extrapolated onsite energies as needed for the resulting four-site charging Hamiltonian to reproduce the QDFlow occupations among nearby charge configurations, including the total occupation of each merged island. The resulting parameters therefore provide a consistent extension of the four-site charging description into configurations with fewer resolved islands, rather than uniquely determined parameters of the original configuration.
The sensor signals and occupation maps always correspond to the original gate setting.

To assess the consistency of this procedure, we performed three four-sample extractions along the same scan for 16 four-dot devices with a missing island. The resulting mean absolute differences were $0.00691$, $0.00309$, and $0.000121$~meV for $\epsilon_i$, $U_i$, and $V_{ij}$, respectively.

\begin{table*}[t]
\caption{QDFlow parameters used in the physical, sensor, and measurement-augmentation models. Here $\mathcal{U}(a,b)$ and $\operatorname{Log\,\mathcal{U}}(a,b)$ denote uniform and log-uniform sampling, respectively, and $\Delta S=P_{99}(S)-P_1(S)$ is the robust range of a clean sensor map. Rows marked ``computed'' are outputs derived by QDFlow rather than independently sampled inputs.}
\label{tab:qdflow-defaults}
\centering
\scriptsize
\renewcommand{\arraystretch}{1.08}
\begin{tabular}{@{}p{0.14\textwidth}p{0.22\textwidth}p{0.18\textwidth}p{0.36\textwidth}@{}}
\hline\hline
Symbol & QDFlow field & Value or range & Meaning \\
\hline
$x$ & \texttt{x} & $[-500,500]$ nm, 151 points & Nanowire coordinate and numerical grid for four dots \\
$x_i$ & \texttt{gates[i].mean} & $(-400,-300,\ldots,400)$ nm & Nine fixed gate centers at 100-nm intervals; no placement error \\
$V_{{\rm ref},i}$ & \texttt{base\_P} & $\mathcal{U}(2,12)$ mV & Device-specific plunger reference (in the occupation-network dataset, $20\%$ of devices instead have all four references in $[3.25,3.30]$ or $[14.70,14.75]$ mV; Hubbard, tuning, and test evaluations use only native $\mathcal{U}(2,12)$ mV devices) \\
$V_{b_j}$ & \texttt{gates[2b].peak} & $\mathcal{U}(-9.5,-6.5)$ mV & Internal barriers after the $-3$-mV shift \\
$V_{b,\rm ext}$ & external barrier peaks & $\mathcal{U}(-8.5,-5.5)$ mV & External reservoir barriers \\
$\rho_i$ & \texttt{gates[i].rho} & $\mathcal{U}(10,20)$ nm & Cylindrical gate radius \\
$h_i$ & \texttt{gates[i].h} & $|\mathcal N(80,5)+\mathcal N(0,0.15)|$ nm & Common device height plus independent gate variation \\
$\lambda_i$ & \texttt{gates[i].screen} & $\operatorname{Log\,\mathcal{U}}(75,150)$ nm & Gate-to-wire screening length \\
$q$ & \texttt{q} & $-1$ & Carrier charge sign for electrons \\
$g_0$ & \texttt{g\_0} & $\operatorname{Log\,\mathcal{U}}(0.0055,0.008)$\newline$({\rm meV\,nm})^{-1}$ & Density-of-states coefficient \\
$\mu$ & \texttt{mu} & $0.5$ meV & Reservoir chemical potential \\
$V_L,V_R$ & \texttt{V\_L}, \texttt{V\_R} & independently $\mathcal{U}(-0.02,0.02)$ mV & Left- and right-reservoir potential offsets \\
$\beta$ & \texttt{beta} & $\operatorname{Log\,\mathcal{U}}(10,1000)\;{\rm meV}^{-1}$ & Inverse temperature used in the density calculation \\
$K_0$ & \texttt{K\_0} & $\operatorname{Log\,\mathcal{U}}(0.5,50)\;{\rm meV\,nm}$ & QDFlow-default Coulomb-kernel strength \\
$\sigma$ & \texttt{sigma} & $\mathcal{U}(40,80)$ nm & Short-distance regularization of the Coulomb kernel \\
$\gamma$ & \texttt{island\_relative\_cutoff} & $0.15$ & Density threshold used to identify islands \\
$Z_{\min}$ & \texttt{island\_min\_occupancy} & $10^{-3}$ & Minimum integrated density retained as an island \\
$c_k$ & \texttt{c\_k} & $\operatorname{Log\,\mathcal{U}}(0.25,6)\;{\rm meV\,nm}$ & Kinetic contribution; \texttt{ck\_scale}$=1$ \\
$\eta_C$ & \texttt{cap\_model\_matrix\_}\newline\texttt{softening} & $10^{-6}$ & Numerical regularizer in $E_{ij}$ \\
$(x_s^{(0)},y_s^{(0)},z_s)$ & Nominal sensor positions & $x_s^{(0)}=(-300,-100,100,300)$ nm; $y_s^{(0)}=-250$ nm; $z_s=0$ & Four sensors evenly spaced along the nanowire \\
$\delta x_s,\delta y_s$ & Sensor-placement offsets & independently $\mathcal N(0,(30~{\rm nm})^2)$ & Device-to-device placement error added to each sensor coordinate \\
$d_s$ & Shortest sensor--wire distance & $|{-250~{\rm nm}}+\delta y_s|$ & Derived from the randomized transverse sensor position \\
$\lambda_s$ & Charge-to-sensor screening length & $\operatorname{Log\,\mathcal{U}}(75,150)$ nm & Screening of the sensor response, shared by all four sensors \\
$\sigma_{\rm w},\sigma_{\rm p}$ & White- and pink-noise standard deviations & independently $\mathcal{U}(0.003,0.010)\Delta S$ & Uncorrelated Gaussian noise and two-dimensional $1/f$-correlated noise \\
$A_{\rm RTN},\sigma_{\rm RTN},\tau_{\rm L},\tau_{\rm H}$ & Telegraph jump and dwell parameters & $A_{\rm RTN}\sim \mathcal{U}(0.005,0.020)\Delta S$; $\sigma_{\rm RTN}=0.25$ (in units of $S$); $\tau_{\rm L},\tau_{\rm H}\in[10,79]$ pixels & Mean jump, jump-to-jump spread, and independently sampled mean dwell lengths of the two telegraph levels \\
$\ell_{\rm lat}$ & Mean latching displacement & $\mathcal{U}(0.2,1.5)$ pixels; either scan direction & Geometrically distributed displacement of each scan line \\
$w_{\rm br}$ & Transition-broadening width & $\mathcal{U}(0.2,0.8)$ pixels & Width of the normalized $\operatorname{sech}^2$ convolution along the first scan axis \\
$A_{\rm ud},d_{\rm ud},w_{\rm ud},\alpha_{\rm ud}$ & Unintended-dot transition parameters & $A_{\rm ud}\sim \mathcal{U}(0.005,0.030)\Delta S$; $d_{\rm ud}\sim \mathcal{U}(8,20)$ pixels; $w_{\rm ud}\sim \mathcal{U}(0.8,2.5)$ pixels; $\alpha_{\rm ud}\sim \mathcal{U}(0,1)$ & Amplitude, spacing, width, and offset of a randomly oriented family of smooth charge steps \\
\hline
$F_i,G_{ij},V_i',\Phi,n,$\newline$\epsilon_{\rm TF},I_i,Z_i,\bar{x}_i,$\newline$E_{ij},Q_i,w_{si},S_s$ & --- & computed & Gate response, density, islands, integer occupations, and sensor output \\
\hline\hline
\end{tabular}
\end{table*}

\begin{figure*}[!tp]
\begin{minipage}[t]{0.48\textwidth}
\centering
\includegraphics[width=\linewidth]{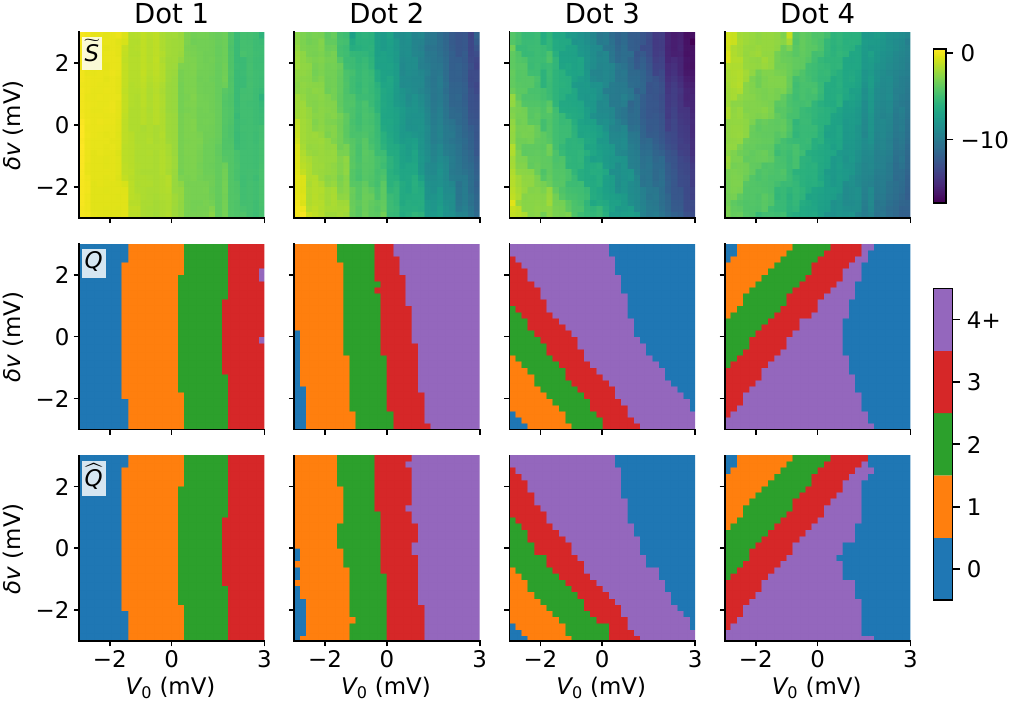}
\caption{{Standard-model reconstruction corresponding to Fig.~\ref{fig:paper-occupation-merged-example}{} in the main text.}}
\label{fig:standard-occupation-fig4}
\end{minipage}\hfill
\begin{minipage}[t]{0.48\textwidth}
\centering
\includegraphics[width=\linewidth]{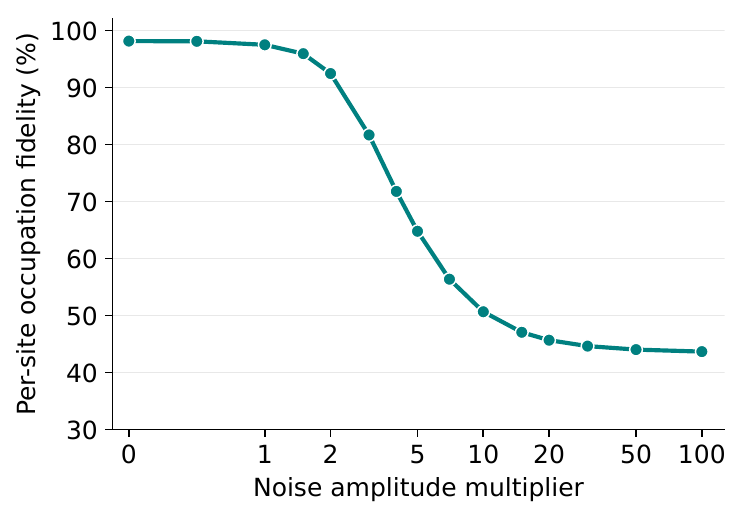}
\caption{Per-site occupation fidelity of the standard model on 1,000 test devices. We scale the amplitudes of white noise, pink noise, random telegraph noise, and unintended-dot transitions by the same factor, keeping latching and transition broadening fixed. A factor of one corresponds to the noise levels in Table~\ref{tab:qdflow-defaults}.}
\label{fig:occupation-noise}
\end{minipage}
\end{figure*}

\section{Network training}
\label{app:training}

Starting from the network trained on unnormalized maps, we use Adam to fine-tune the four-dot occupation network on normalized maps. Each epoch uses batches of 128 devices with one of three noise realizations drawn at random per device. We use a learning rate of $10^{-4}$ for 58 epochs and $2\times10^{-5}$ for seven more. The highest validation fidelity occurs at epoch 64. These 65 epochs take about 45 minutes on one NVIDIA RTX A6000 GPU. For the larger arrays, we fine-tune this model at $2\times10^{-5}$ in batches of 128 four-dot windows. The mean validation fidelity across array sizes is highest at epoch 24 of 25.

We fine-tune the Hubbard and voltage-tuning networks using Adam and AdamW, respectively, in batches of 128 devices. For voltage tuning we sample 256 targets per device per epoch. We use learning rates of $5\times10^{-5}$ and $5\times10^{-6}$ for up to 20 and 10 epochs, respectively. At each rate we stop after four epochs without improvement and restore the weights with the lowest validation loss.

We then reconstruct $\widehat Q$ from normalized maps and fine-tune only the voltage-tuning network that takes $\widehat Q$ as input. Of the 100 epochs at $5\times10^{-6}$, we retain epoch 11, which gives the lowest validation Huber loss.
\end{document}